\documentclass[%
 reprint,
superscriptaddress,
 amsmath,
 amssymb, 
 aps,  
]{revtex4-2}

\usepackage{graphicx}
\graphicspath{{plots/fig1/}{plots/fig2/}{plots/fig3/}{PDF_output/}{Final_plots/}}
\usepackage{comment}
\usepackage{soul}
\usepackage{dcolumn}
\usepackage{bm}
\usepackage{hyperref}

\usepackage{xfrac}
\usepackage{siunitx}
\usepackage[T1]{fontenc} 
\usepackage[dvipsnames]{xcolor}
\usepackage{ulem}
\usepackage{tikz}
\usepackage{upgreek}
\usepackage{blindtext} 
\usepackage{wasysym}

\renewcommand{\section}[1]{%
	\par\vspace{2ex}%
	\noindent\textbf{\MakeUppercase{#1}}
	\par
}
\renewcommand{\subsection}[1]{%
	\par
	\noindent\textbf{#1}
	\par
}

\makeatletter
\def\doauthor#1#2#3{%
  \ignorespaces#1\unskip\@listcomma
  \begingroup
   #3%
  \@if@empty{#2}{\endgroup{}{}}{\endgroup{\comma@space}{}%
   \begingroup
    \def\@join##1##2##3{\@if@empty{##2}{\frontmatter@footnote{##3}}{##2\comma@space\frontmatter@footnote{##3}}}%
    #2%
   \endgroup}%
  \space \@listand
}%
\makeatother

\colorlet{ForestGreen}{Black}
\begin{document}

\preprint{APS/123-QED}
\title{Electrical stabilization of surface-induced charge noise for optically integrated quantum repeater nodes}

\author{Adil Han Dogan}
\thanks{These two authors contributed equally to this work.}
\altaffiliation[Present address: ]{University of Michigan, Ann Arbor, Michigan, USA.}
\affiliation{3rd Institute of Physics, IQST, and Research Center SCoPE, University of Stuttgart, Stuttgart, Germany}

\author{Timo Steidl}
\thanks{These two authors contributed equally to this work.}
\affiliation{3rd Institute of Physics, IQST, and Research Center SCoPE, University of Stuttgart, Stuttgart, Germany}

\author{Pierre Kuna}
\affiliation{3rd Institute of Physics, IQST, and Research Center SCoPE, University of Stuttgart, Stuttgart, Germany}


\author{Rainer St\"ohr}
\affiliation{3rd Institute of Physics, IQST, and Research Center SCoPE, University of Stuttgart, Stuttgart, Germany}


\author{Wolfgang Knolle}
\affiliation{Department of Sensoric Surfaces and Functional Interfaces, Leibniz-Institute of Surface Engineering (IOM), Leipzig, Germany}

\author{Misagh Ghezellou}
\author{Jawad Ul-Hassan}
\affiliation{Department of Physics, Chemistry and Biology, Linköping
	University, Linköping, Sweden}

\author{J\"org Wrachtrup}
\affiliation{3rd Institute of Physics, IQST, and Research Center SCoPE, University of Stuttgart, Stuttgart, Germany}
\affiliation{Max Planck Institute of Solid State Research, Stuttgart, Germany}
	
\author{Vadim Vorobyov}
\email[]{v.vorobyov@pi3.uni-stuttgart.de}
\affiliation{3rd Institute of Physics, IQST, and Research Center SCoPE, University of Stuttgart, Stuttgart, Germany}


\begin{abstract}
	\noindent Solid-state color centers are a promising platform for multi-node quantum networks.
	They offer long coherence times, can serve as multi-qubit quantum repeater nodes with electron and auxiliary nuclear spin qubits, and can be integrated into nanophotonic structures with sub-wavelength light localization.
	However, fluctuating charges in the solid-state environment cause spectral diffusion, a universal challenge in solid-state quantum systems.
	The resulting random shifts of the optical transition frequency lead to spectral wandering and line broadening, particularly near material interfaces and in nanostructures.
	Here, we suppress spectral diffusion of single V2 centers in 4H-SiC nanopillars by using a Schottky contact placed close to the nanostructures to control the local charge environment.
	Under reverse bias, the drift rates between consecutive photoluminescence excitation scans stay below \SI{0.7}{\mega\hertz\per\second}, comparable to those of bulk emitters.
	These low drift rates enable active feedback control, which limits the overall spectral wandering to about \SI{40}{\mega\hertz}.
	This exceeds the spectral stability of group-IV color centers in diamond nanostructures, despite their inversion symmetry which grants them first-order insensitivity to electric fields.
	By combining electronic and photonic integration in a compact design, our approach establishes silicon carbide as a platform for quantum networks with distributed quantum repeater nodes, where spectral diffusion in nanophotonic structures is suppressed.

\end{abstract}

\maketitle

\section{Introduction}

\noindent The prospect of on-chip integration and scalability has made optically addressable solid-state spin systems a compelling platform for quantum networks.
Remarkable demonstrations comprise network-based qubit teleportation~\cite{hermansQubitTeleportationNonneighbouring2022}, error-corrected quantum information processing~\cite{Taminiau.2014, Waldherr.2014,Abobeih.2022}, the longest spin memories that have been shown to date~\cite{zhongOpticallyAddressableNuclear2015,bradleyTenQubitSolidStateSpin2019}, and distributed entangled states in a multi-node quantum network~\cite{Togan.2010,Bernien.2013,Humphreys.2018,Pompili.2021,Knaut.2024}.
Key to this quantum connectivity is an efficient interface between single photons and spin qubits, calling for nanophotonic integration of solid-state defects.
Nanophotonics enables enhanced photon collection efficiencies~\cite{widmannCoherentControlSingle2015, radulaskiScalableQuantumPhotonics2017,burekFiberCoupledDiamondQuantum2017}, control over  the local density of optical states (LDOS)~\cite{faraonCouplingNitrogenVacancyCenters2012,rugarQuantumPhotonicInterface2021,crookPurcellEnhancementSingle2020}, and ultimately scalable on-chip integration of multiple emitters in the solid-state~\cite{liHeterogeneousIntegrationSpin2024,wanLargescaleIntegrationArtificial2020}.

The solid-state host, however, comes at a price: fluctuating charges in the emitter's vicinity cause spectral diffusion of its optical transition, a univesal challenge in solid-state quantum systems \cite{faraonCouplingNitrogenVacancyCenters2012,kuhlmannTransformlimitedSinglePhotons2015,neillFluctuationsEdgeDefects2013}.
This effect is particularly severe in nanostructures, where emitters are inevitably close to surfaces and interfaces.
Even for centrosymmetric group-IV color centers in diamond~\cite{iwasakiGermaniumVacancySingleColor2015a,evansNarrowLinewidthHomogeneousOptical2016,trusheimLeadrelatedQuantumEmitters2019,trusheimTransformLimitedPhotonsCoherent2020}, which are inherently insensitive to charge fluctuations to first order due to their vanishing permanent dipole, spectral diffusion remains a major challenge when integrated in nanophotonic structures~\cite{machielseQuantumInterferenceElectromechanically2019,wanLargescaleIntegrationArtificial2020,rugarNarrowLinewidthTinVacancyCenters2020}.

The key to suppressing spectral diffusion lies in controlling the charge environment of the defect.
In 4H silicon carbide (4H-SiC), depleting charge carriers via band bending mitigates spectral diffusion and yields near-Fourier-limited linewidths.
It also enables Stark tuning over several gigahertz while preserving long spin coherence times~\cite{Anderson.2019, steidlSingleV2Defect2025, schellerQuantumenhancedElectricField2025}.
Despite these efforts, results are limited to bulk emitters with low photon collection efficiencies.
In nanophotonic structures, surface passivation offers an alternative solution to charge control and has been successfully employed to increase photon lifetimes in nanophotonic resonators~\cite{borselliMeasuringRoleSurface2006, kurumaSurfacepassivatedHighQGaAs2020}.
However, this requires detailed knowledge of the surface chemistry, and its on the spectral stability of embedded defects remains unexplored.
Alternatively, heralded preparation via check-probe spectroscopy circumvents spectral diffusion rather than suppressing it, at the cost of a lower rate, since most preparation attempts are discarded and the emitters remain spectrally stable only in the dark~\cite{CheckProbe2025}.

Here, we suppress spectral diffusion of single silicon vacancies (V2) defects in 4H-SiC nanopillars ($\sim$\SIrange{600}{650}{\nano\meter} diameter).
The emitters exhibit spectral stability on par with bulk defects with drift speeds below \SI{0.7}{\mega\hertz\per\second}, combined with a $\sim$2--4-fold enhancement in photon collection efficiency from nanostructures.
Active feedback control limits the overall spectral wandering to about \SI{40}{\mega\hertz}.
Spectral diffusion is suppressed by depleting the charge environment of the emitter via a reverse-biased Schottky junction post-fabricated onto the nanophotonic structures.
This approach benefits from the robust charge state of the V2 color centers~\cite{steidlSingleV2Defect2025}, which, in contrast to single divacancies in silicon carbide~\cite{Anderson.2019,delascasasStarkTuningElectrical2017} or T centers in silicon~\cite{day2024electrical}, remains bright over a wide reverse-bias range without ionizing.
Finite-element simulations (COMSOL)~\cite{COMSOL} support our results and identify optically excited surface charges as the dominant source of spectral wandering in nanostructures.
Furthermore, we investigate the direction-dependent DC Stark tuning of the V2, revealing asymmetric, hysteresis-like behavior that depends on the deposited optical energy.
Moreover, we show for spectrally stabilized emitters coherent spin control, with bulk-like ODMR contrast and an inhomogeneous dephasing time of $T_2^* = \SI{1.59}{\micro\second}$ at zero magnetic field.
In addition, we Stark-tune a nanopillar defect into resonance with a well-characterized emitter~\cite{KunaLocalize25Nuc2025} embedded in a solid immersion lens (SIL) in a separate setup, and maintain long-term frequency matching via active stabilization.
By reconciling spectral stability with nanophotonic integration, our results provide key building blocks for quantum repeater nodes in scalable spin-photon networks.

\begin{figure*}
	\centering
	\includegraphics[width=\textwidth]{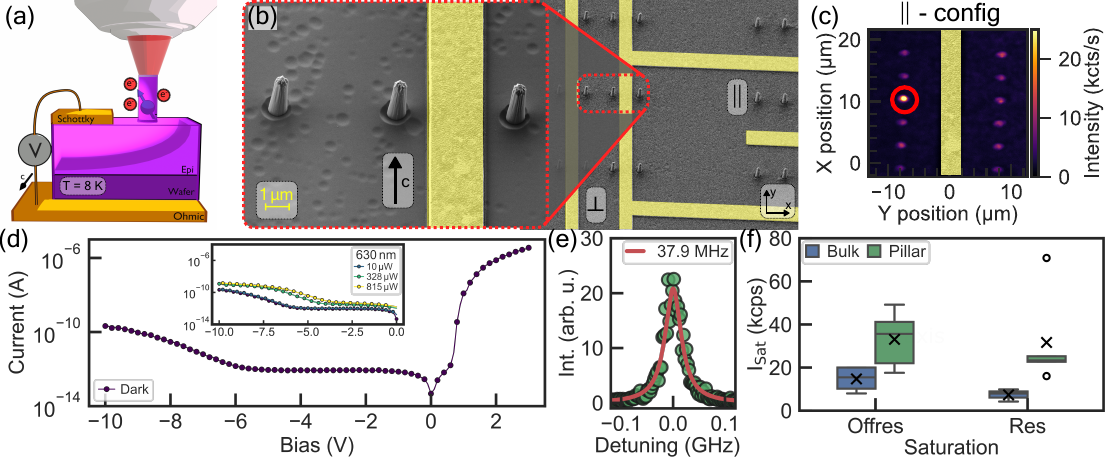}
	\caption{V2 color center integrated in nanopillars next to Schottky junction:
		\textbf{(a)} Schematic of the hybrid Schottky device, showing the depletion region and a V2 center integrated in a nanopillar with surface charge traps.
		\textbf{(b)} SEM image of the nanopillars and Schottky electrodes (golden) in two different orientations on 4H-SiC (grey).
		\textbf{(c)} Confocal micrograph of the integrated V2 center in the vicinity of the Schottky contact ($\thicksim $ 6.2\,µm for parallel configuration, $\thicksim $ 1.5\,µm for perpendicular configuration respectively).
		\textbf{(d)} Current--voltage (I--V) characteristic of the Schottky diode under forward and reverse bias in darkness. Inset: reverse current under \SI{630}{\nano\meter} laser illumination.
		\textbf{(e)} Photoluminescence excitation (PLE) spectrum of a single V2 center within the depletion zone at low resonant power.
		\textbf{(f)} Box-and-whisker plot of off-resonant and resonant saturation countrates of multiple V2 centers in bulk (blue) and pillars (red).
	}
	\label{fig1}
\end{figure*}

\section{Results}

\noindent 
As a model system, we choose nanopillars hosting V2 centers combined with Schottky junctions at cryogenic temperatures.
The V2 center is a negatively charged silicon vacancy at the quasi-cubic lattice site of 4H-SiC, known as a bright single-photon emitter with long spin memory lifetimes~\cite{nagy2019high,widmannCoherentControlSingle2015,babinFabricationNanophotonicWaveguide2022}.
At cryogenic temperatures, it can be addressed by resonant excitation at \SI{1.352}{\electronvolt} ($\sim$\SI{916}{\nano\metre}) via two spin-selective optical transitions, A$_1$ and A$_2$, which connect the $m_s = \pm 1/2$ and $\pm 3/2$ manifolds and are split by $\sim$\SI{1}{\giga\hertz}~\cite{babinFabricationNanophotonicWaveguide2022}.
The electrodes are placed in close proximity to the nanopillars, where etching and the subsequent formation of a native oxide under ambient conditions introduce additional surface traps for fluctuating charges (see Figure~\ref{fig1}a).
The Cr/Au electrodes were deposited at distances of $\sim$\SIrange{1}{6}{\micro\metre} from the nanopillar base in two orientations: perpendicular ($\vec{E}\perp\vec{d}$) and parallel ($\vec{E}\parallel\vec{d}$) to the in-plane crystal $c$-axis (emitter dipole $ \vec{d}$ orientation).
The respective electrode configurations are shown in the insets of Figure~\ref{fig1}b.
Schottky contacts are fabricated in a post-processing step after nanopillar formation.
The presented fabrication process is compatible with other photonic structures and enables electrode placement with flexible lateral and vertical separation from the emitter, down to $\sim$\SI{500}{\nano\metre} (see Supplementary Note I).

First, we perform photoluminescence excitation (PLE) measurements on bulk V2 centers near the Schottky electrodes to verify that our depletion contacts reproduce the spectral stabilization reported previously~\cite{steidlSingleV2Defect2025} (see Supplementary Note I).
Next, nanopillars containing single V2 centers are identified in confocal scans by their enhanced photon collection efficiency (see Figure~\ref{fig1}c).
The high-resolution I--V characteristic of the Schottky diode measured in dark shows diode behavior with negligible reverse current (Figure~\ref{fig1}d).
The forward current is limited by contact resistance.
Under monochromatic sub-bandgap illumination, a photocurrent emerges due to photoexcited charge carriers~\cite{szePhysicsSemiconductorDevices2006}. 
The device characterization is complemented by low temperature current--voltage measurements and frequency-dependent capacitance--voltage (C--V) measurements (see Supplementary Note I).
Single-scan PLE spectra of nanopillar-integrated V2 centers reveal near Fourier-limited linewidths, even in the absence of a bias voltage \cite{babinFabricationNanophotonicWaveguide2022} (Figure~\ref{fig1}e; discussed further below).
To quantify the nanophotonic enhancement of photon collection, we perform saturation measurements on V2 centers in bulk and in nanopillars under both off-resonant and resonant excitation (Figure~\ref{fig1}f; full data in Supplementary Figure~S1).
This corresponds to an enhancement of $\sim$2 and $\sim$3--4 for off-resonant and resonant excitation, respectively.

\begin{figure*}
	\includegraphics[width=\textwidth]{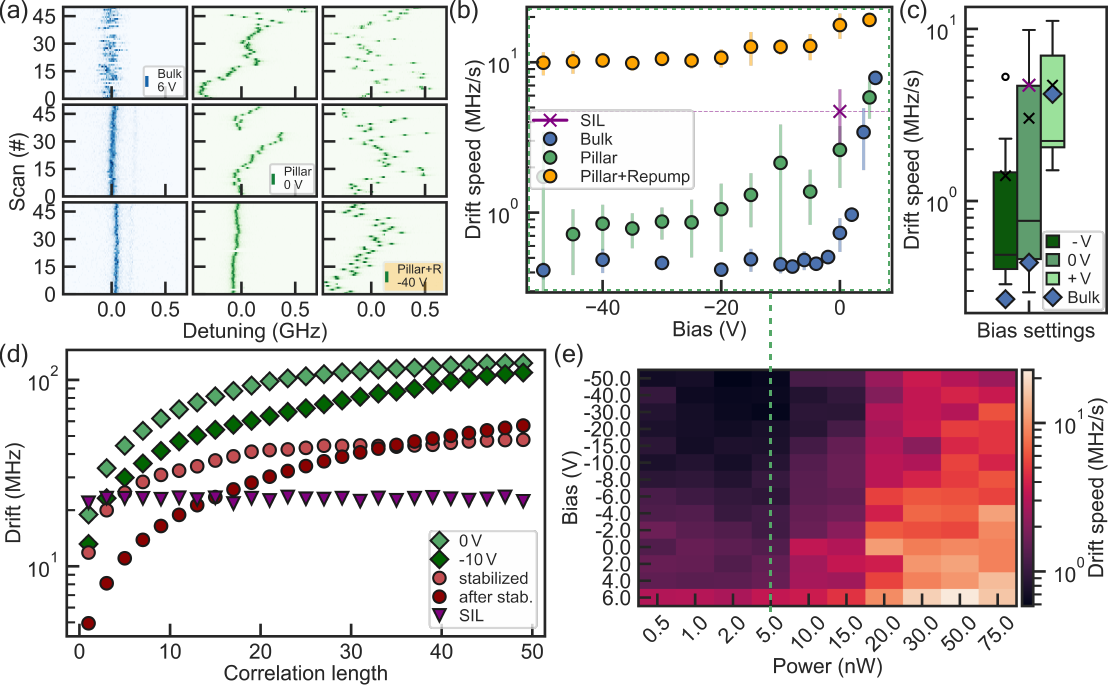}
	\caption{Optical photoluminescence measurement spectroscopy of V2 centers in nanopillars:
		\textbf{(a)} Exemplary PLE measurements for a bulk emitter (left column), nanopillar-integrated V2 (center) and the same V2 using a repump laser (\SI{728}{nm}, \SI{200}{\micro\watt}) at the beginning of each PLE scan (right).
		Middle row shows PLE spectra at zero applied bias, where only the built-in field of the Schottky junction is present.
		The upper (lower) row shows degraded (improved) spectral stability under positive (negative) bias applied to the Schottky electrode in the perpendicular configuration.
		\textbf{(b)} Spectral stability of the PLE line for the three cases shown in (a) over an extended voltage range, quantified by line-to-line ($\frac{1}{T\cdot(N-1)}\sum_{\text{i}=1}^{N-1} |f_{\text{i}+1} - f_{\text{i}}|$) correlation between consecutive scans ($T$ is the duration of each scan).
		Measurements were performed at a resonant laser power of \SI{5}{\nano\watt} per transition.
		The purple cross (line) indicates the stability of a V2 center embedded in a SIL on a separate sample, which is used for inter-setup frequency tuning (see below).
		\textbf{(c)} Box-plot statistics of the PLE stability of nanopillar emitters at zero bias, at \SI{+6}{\volt}, and under strong reverse bias ($\leq \SI{-10}{\volt}$).
		Blue diamonds denote the mean values for bulk emitters under the respective conditions, while the purple cross indicates the mean stability of a V2 center in a SIL.
		\textbf{(d)} Drift speed versus correlation length, i.e. the number of scans between compared PLE measurements.
		Markers represent unbiased (light green diamonds), \SI{-10}{V} (dark green diamonds), active stabilization (orange circle), constant \SI{-35}{V} after long-term active stabilization (red circle), and a reference emitter in a SIL (purple triangles).
		A correlation length of one corresponds to the drift speed shown in (b) and (c).
		\textbf{(e)} Spectral drift speed of a pillar emitter mapped two-dimensionally as a function of bias voltage and resonant laser power.
		The green dashed line marks the resonant power (\SI{5}{nW}) used in (b).
	}
	\label{fig2}
\end{figure*}

\noindent 
Repeated PLE scans reveal key differences between bulk and nanopillar emitters with respect to spectral stability.
In the unbiased case, bulk emitters exhibit spectrally stable but broad lines, whereas the nanopillar-integrated V2 shows narrow lines with a fluctuating spectral position (Figure~\ref{fig2}a).
Spectral diffusion is further increased by off-resonant repumping with a \SI{728}{\nano\metre} laser (\SI{200}{\micro\watt}) at the beginning of each scan, consistent with the idea of laser-induced spectral diffusion due to charge redistribution~\cite{zhangLaserInducedSpectralDiffusion2025a}.
Applying a negative bias to the nearby Schottky electrode narrows the bulk linewidth and stabilizes the already narrow pillar emitter.
Conversely, a positive bias deliberately degrades the spectral properties of all emitters.
To assign a figure of merit for these effects, we extract the spectral drift speed from the line-by-line evolution of the PLE spectra, normalized to units of \si{\hertz\per\second}.
Figure~\ref{fig2}b shows the drift speed as a function of the applied bias voltage.
Under reverse bias, the pillar emitter surpasses the scan-to-scan stability of a V2 center in a SIL, despite the SIL's large diameter of \SI{15}{\micro\metre} and the emitter being $\sim$\SI{7.5}{\micro\metre} far from any etched surface.
As the reverse bias increases, the spectral stability of the pillar emitter further improves and reaches -- with a drift speed below \SI{0.7}{\mega\hertz\per\second} -- bulk-like performance.
We stress that unlike other color centers~\cite{Anderson.2019,delascasasStarkTuningElectrical2017,day2024electrical}, the V2 center remains in its bright negative charge state throughout the applied bias range.
This observation shows that the robust charge state stability of the V2 center is preserved in nanophotonic structures, which has been previously reported only in bulk~\cite{steidlSingleV2Defect2025}.
The drift speed is increased over the entire voltage range with off-resonant repumping due to photoexcited charge carriers (as described in Figure~\ref{fig1}d).
Statistics over a few emitters in different pillars confirm the trend of reduced drift for applied reverse bias (Figure~\ref{fig2}c).
Mean values for bulk emitters are shown for comparison.
The stabilization under reverse bias is reproducible for the investigated pillar emitters, demonstrating that the effect is robust against variations in emitter position and local surface conditions.
We analyze the total drift as a function of the correlation length in Figure~\ref{fig2}d, i.e.\ the number of scans between compared PLE spectra.
This quantifies the long-term stability of an emitter by increasing the temporal separation between correlated PLE scans.
The drift of the nanopillar emitters increases with correlation length until saturation, while the SIL emitter remains comparatively stable.
Beyond a correlation length of five scans, the drift of the biased/stabilized pillar emitter exceeds that of the SIL emitter.
The scan duration differs between measurements.
Supplementary Figure~S6d therefore shows the corresponding drift speeds, also for a bulk defect, for direct comparison.
One exceptional case is observed after hours of stabilization (dark red dots).
For stabilized emitters with low drift speeds, active stabilization can be employed to suppress this long-term drift by adjusting the bias voltage in real time based on the PLE line position, similar to~\cite{hrunskiElectricallyTunableTwophoton2026}.
As the pillar emitter is actively controlled, the long-term drift is reduced to the defect's linewidth of $\sim$ \SI{40}{\mega\hertz} (Figure~\ref{fig1}e).
The short-term stability, however, remains the same under active stabilization.
We observe a lasting effect of the active stabilization.
After several hours of feedback, an emitter held at a constant bias of $U_{\text{bias}} = \SI{-35}{\volt}$ without further correction exhibits improved short-term stability (Figure~\ref{fig2}d; see stable segments in Supplementary Figure~S10d).
However, long-term drifts and spectral jumps are no longer compensated in this case.
Finally, we study how spectral diffusion depends on the optical excitation.
Increasing the resonant laser power leads to a higher drift speed, and the same holds for the off-resonant repump power (Figure~\ref{fig2}e; see  also Supplementary Figure~S6c).
For user dependent practical applications, a trade-off must therefore be found between spectral stability and resonant laser power determining the photon count rate.
\begin{figure*}[t]
	\centering
	\includegraphics[]{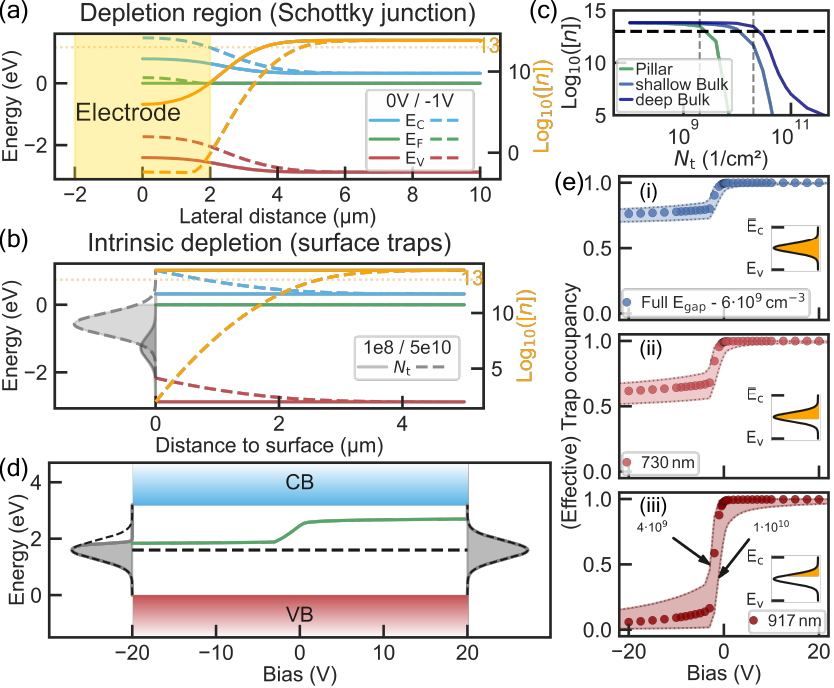}
	\caption{Simulated charge environment of V2 centers in bulk and nanopillars:
		\textbf{(a)} Simulated lateral band diagram near a Schottky contact at a depth of \SI{1}{\micro\metre} in bulk.
		The horizontal axis denotes the lateral distance, and the shaded golden area marks the electrode position at the surface.
		Valence band ($E_{\text{V}}$), conduction band ($E_{\text{C}}$), and electron quasi-Fermi level ($E_{\text{F}}$) are shown for \SI{0}{\volt} (solid) and \SI{-1}{\volt} (dashed) bias.
		On the right axis, the free carrier concentration (orange) is shown for both bias conditions, using the same line styles as the bands.
		The faded dashed orange line indicates the depletion threshold of \SI{1e13}{\per\cubic\centi\metre}, below which near Fourier-limited linewidths are expected. 
		\textbf{(b)} Band diagram as a function of depth below the surface, with low (solid) and high (dashed) surface charge trap density.
		The surface states (grey) are modeled as a Gaussian distribution centered in the band gap.
		\textbf{(c)} Electron concentration versus surface trap density $N_{\mathrm{t}}$ in a \SI{650}{\nano\metre} pillar (green), in bulk at equal distance from an etched surface (blue), and deep in the bulk (dark blue). Dashed grey lines indicate the plausible range of $N_{\mathrm{t}}$ for our sample.
		\textbf{(d)} Simulated band diagram at the pillar surface for different bias voltages at the nearby electrode, assuming $N_{\mathrm{t}} = \SI{6e9}{\per\square\centi\metre}$.
		For clarity, all bands are referenced to the local valence band edge ($E_{\text{V}} = 0$), which highlights the relative shift of the electron quasi-Fermi level $E_{\text{F}}$ with respect to $E_{\text{C}}$ and $E_{\text{V}}$.
		\textbf{(e)} Effective surface trap occupancy as a function of bias at the nearby electrode, calculated from the shift of the Fermi level.
		Shown are (i) all traps (blue) and the traps that can be photo-ionized by (ii) the off-resonant repump laser, i.e.\ lying within $E(\SI{728}{\nano\metre})$ below $E_{\text{C}}$ (red), and (iii) the resonant laser, i.e.\ within $E(\SI{917}{\nano\metre})$ below $E_{\text{C}}$ (dark red); the corresponding energy ranges are illustrated in the insets.
		Points correspond to $N_{\mathrm{t}} = \SI{6e9}{\per\square\centi\metre}$, and shaded areas indicate the variation across the plausible range of $N_{\mathrm{t}}$ from (c).
	}
	\label{fig3}
\end{figure*}

\noindent 
Charge depletion as a means to narrow the PLE linewidth of bulk V2 centers has been established in previous work~\cite{schellerQuantumenhancedElectricField2025,steidlSingleV2Defect2025} and is increasingly adopted in the silicon carbide community.
Although, in principle, a metal contact on any semi-insulating material forms a Schottky junction, a comparable benefit has not yet been demonstrated in diamond.
The key lies in the interplay between the optical excitation wavelength of the color center and the donor species of the host material.
In diamond, the \SI{532}{\nano\metre} laser used to off-resonantly excite NV centers continuously drives trapping and detrapping of the deeper nitrogen donors, thereby preventing the formation of a depletion zone.
In contrast, the V2 center is operated with near-infrared lasers, which ionize the shallow nitrogen donors in 4H-SiC but cannot repopulate them from the valence band.
Band bending near the Schottky junction thus depletes the region of free carriers, which extends over several to tens of micrometers with increasing reverse bias (Figure~\ref{fig3}a).
This gives rise to narrow linewidths due to suppressed spectral diffusion.


Interestingly, emitters embedded in nanophotonic structures exhibit narrow single-scan linewidths even without any applied bias.
Indeed, V2 centers in pillars (Figure~\ref{fig1}e), waveguides~\cite{krumreinWaveguideintegratedColourCentres2026}, and membranes~\cite{heilerSpectralStabilityV22024} routinely show narrow (below \SI{50}{\mega\hertz}) linewidths.
As in the biased bulk case, this results from a strong reduction of fast-fluctuating free charges around the color center.
Here, however, depletion is driven by introduced surface traps at the crystal surfaces~\cite{luthSolidSurfacesInterfaces2015}.
These surface traps capture free carriers and originate from terminating the crystal, fabrication-induced damage or gradual degradation of the interface, e.g.\ by oxidation (see XPS analysis in Supplementary Figure~S8).
This is supported by our COMSOL simulations, which show that a higher surface trap density leads to stronger band bending and a lower free carrier concentration inside the nanostructure (Figure~\ref{fig3}b,c).

Narrow linewidths (below \SI{50}{\mega\hertz}) are expected once the free electron concentration falls below a threshold~\cite{steidlSingleV2Defect2025} (Supplementary Figure~S5a).
Sweeping the surface trap density in the simulation shows when this threshold is reached for a \SI{650}{\nano\metre} pillar, for bulk at a similar depth, and deep in the bulk (Figure~\ref{fig3}c).
Comparing these results with our observations define limits to the plausible surface trap density of our sample (Supplementary Note~IV).
For further discussions, we assume $N_{\mathrm{t}} = \SI{6e9}{\per\square\centi\metre}$ as a representative value, at the lower end of literature consensus of \SIrange{e10}{e11}{\per\square\centi\metre} obtained from capacitance--voltage and related electrical measurements~\cite{szePhysicsSemiconductorDevices2006,fiorenzaInterfacialElectricalChemical2021}.

The bias applied to the nearby electrode shifts the electron quasi-Fermi level relative to the band edges at the pillar surface (Figure~\ref{fig3}d; Supplementary Figure~S5d).
As a result, the occupation in thermodynamic equilibrium of the mid-gap surface traps changes with bias, e.g.\ between \SI{0}{\volt} and \SI{-20}{\volt}.
This equilibrium occupation is established by a sufficiently long off-resonant repump pulse applied under bias, which we refer to as biased bleaching.
Consequently, the number of traps that can be photo-ionized by the resonant PLE laser varies with the applied bias.
The resulting effective trap occupancy is shown in Figure~\ref{fig3}e for $N_{\mathrm{t}} = \SI{6e9}{\per\square\centi\metre}$ (points), calculated from the shift of the Fermi level (see Supplementary Figure~S5e,f).
The shaded areas correspond to the plausible range of $N_{\mathrm{t}}$.
Using this bias-dependent occupancy as input to a Monte Carlo simulation of spectral diffusion further narrows the plausible range of $N_{\mathrm{t}}$ (Supplementary Figure~S6f).
Under reverse bias, the occupancy of traps accessible to the resonant laser decreases, while a substantial fraction remains accessible to the off-resonant repump.
This explains why the pillar emitter approaches bulk-like stability only without repumping, supporting the hypothesis that optically excited surface charges are the dominant source of spectral diffusion in nanostructures (Figure~\ref{fig2}a,b).

\begin{figure*}[t]
	\centering
	\includegraphics[width=\textwidth]{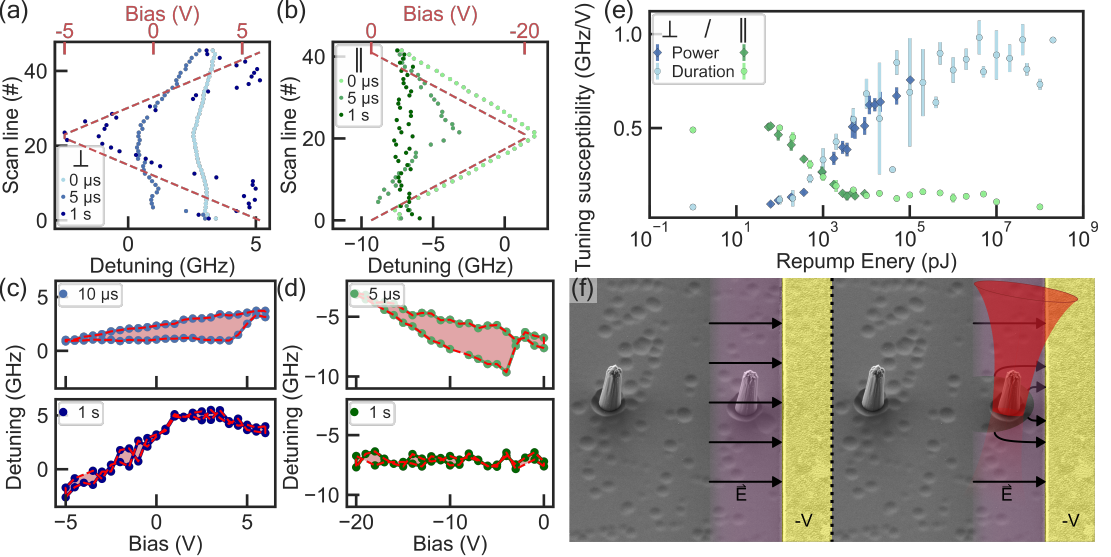}
	\caption{Asymmetric Stark tuning:
		\textbf{(a)} Subsequent PLE measurements of a pillar emitter with perpendicular electrode configuration while ramping the bias voltage (red line) (see schematic sequence in Supplementary Figure~S9a). Off-resonant repump pulses of varying durations are applied at the beginning of each scan (light to dark blue).
		\textbf{(b)} Same as (a) for the parallel electrode configuration (increasing pulse duration from light to dark green).
		\textbf{(c)}, \textbf{(d)} Fitted resonance positions extracted from (a) and (b), respectively, for the two extreme cases of a short repump pulse and near-continuous illumination.
		\textbf{(e)} Tuning susceptibility (effective Stark tuning slope) for the perpendicular (blue) and parallel (green) configurations as a function of the deposited repump energy $E = P \cdot t$, extracted from sweeps of the repump pulse duration (dots) and power (diamonds).
		\textbf{(f)} Schematic of the laser-induced local deformation of the depletion zone and the resulting electric field distribution, supported by simulations (Supplementary Figure~S5b). The illuminated region is shown in red.
	}
	\label{fig4}
\end{figure*}

\noindent 
Beyond spectral stabilization, the Schottky contact enables Stark tuning of the emitters.
We observe an asymmetric response with respect to the bias polarity, both in nanopillars and in bulk.
To investigate this behavior, we record PLE spectra of a pillar emitter in the perpendicular configuration during a triangular bias sweep from \SI{+5}{\volt} to \SI{-5}{\volt} and back (Figure~\ref{fig4}a).
At the beginning of each sweep, an off-resonant laser pulse initializes the charge state of the emitter.
Varying the duration (power) of this repump, we observe that longer pulses change the tuning response from strongly asymmetric with small detuning to nearly symmetric with larger detuning (Figure~\ref{fig4}a).
Recently, similar transient perturbations by optical illumination have been observed for electrically integrated V2 centers~\cite{schwarbergElectricalStarkTuning2026}.
In the parallel electrode configuration, we observe the opposite trend (Figure~\ref{fig4}b).
For short repump pulses, the emitter tunes strongly and linearly with bias, whereas longer pulses progressively reduce the tuning until it vanishes.
The fitted resonance positions for the two extreme repump conditions are shown in Figs.~\ref{fig4}c and d.
Both reveal a pronounced hysteresis between forward and backward sweeps, indicating that photo-excited charges retain a memory of the bias history. 
The tuning susceptibility, i.e., the effective Stark tuning slope in \si{\giga\hertz\per\volt}, is summarized as a function of the deposited repump energy (pulse duration times power) in Fig.~\ref{fig4}e.
It depends solely on the deposited repump energy, irrespective of whether pulse duration or power is varied.
The two configurations show nearly opposite trends: with increasing repump energy, the susceptibility increases for the perpendicular configuration and decreases for the parallel one.
Together, these observations show that the Stark tuning of pillar-integrated V2 centers is governed not only by the applied bias but also by the optically controlled charge environment.
We attribute this behavior to a local deformation of the depletion zone by photo-generated carriers, which screen the electric field at the emitter position (Figure~\ref{fig4}f; see also Supplementary Figure~S5b).
Similar behaviour has been observed in other pillars and also bulk emitters.

\begin{figure*}[t]
	\centering
	\includegraphics[width=\textwidth]{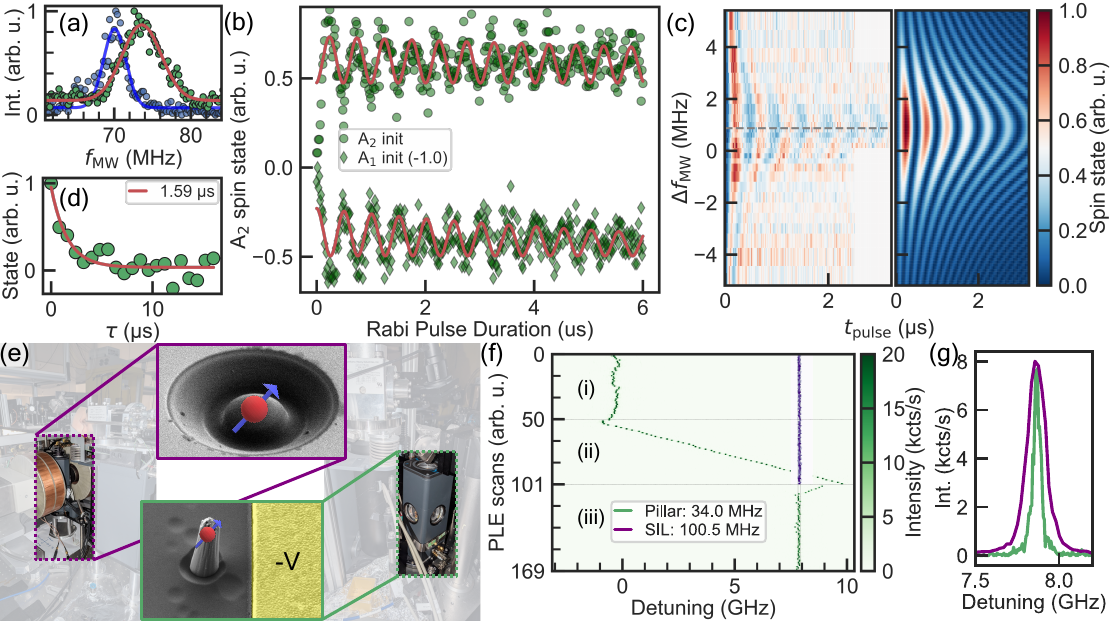}
	\caption{Coherent spin control and frequency matching of two emitters in separate setups:
		\textbf{(a)} Pulsed ODMR spectra of the biased pillar emitter at \SI{-40}{\volt} (green) and a bulk emitter (blue), with resonances at \SI{73.59}{\mega\hertz} and \SI{70.05}{\mega\hertz}, respectively.
		\textbf{(b)} Rabi oscillations of the biased pillar emitter after initialization into the bright and dark spin states, measured with A$_2$ readout. The microwave drive frequency is set to the resonance of the chevron pattern (\SI{74.46}{\mega\hertz}, dashed line in c)).
		\textbf{(c)} Rabi chevron pattern measured by detuning the microwave frequency by a few MHz around the ODMR resonance ($\Delta f = 0$ corresponds to the ODMR frequency in a), shown with a fit to a theoretical model (left: data, right: fit).
		\textbf{(d)} Free induction decay (Ramsey) measurement of the pillar emitter, yielding an inhomogeneous dephasing time of $T_2^* = \SI{1.59}{\micro\second}$ at zero magnetic field.
		\textbf{(e)} The two adjacent experimental setups with separate cryostats hosting the SIL and pillar emitters.
		\textbf{(f)} PLE scans of both emitters showing (i) their initial spectral separation, (ii) Stark tuning of the pillar emitter by sweeping the bias voltage, and (iii) its active stabilization onto the SIL resonance.
		\textbf{(g)} Single PLE scans of the pillar (green, \SI{34}{\mega\hertz} linewidth) and SIL (purple, \SI{100.5}{\mega\hertz}) emitters from region (iii) in (f), demonstrating spectral overlap.
	}
	\label{fig5}
\end{figure*}

\noindent 
Finally, we demonstrate the essential steps towards network integration by characterizing the spin properties of a stabilized pillar emitter.
Its ODMR signal shows a contrast similar to that of a bulk emitter but is shifted in frequency (Figure~\ref{fig5}a).
This shift arises mainly from strain (up to 1\,\permil), which is common in nanostructures~\cite{Krumrein2024Precise} (Supplementary Note~VIII).
We attribute a smaller part of the shift to electric fields (Supplementary Figure~S12).
We observe Rabi oscillations for initialization into both the bright and dark spin states, which could not be achieved for the unstabilized emitter (Figure~\ref{fig5}b).
Moreover, a Rabi chevron pattern confirms coherent control of the spin state (Figure~\ref{fig5}c).
Free induction decay (FID) measurement yields $T_2^* = \SI{1.59}{\micro\second}$ (Figure~\ref{fig5}d).
This value is comparable to previous reports~\cite{feijeLaserInducedCreationCoherent2026} but shorter than bulk-like emitter values~\cite{babinFabricationNanophotonicWaveguide2022}, as no static magnetic field is applied.
We further demonstrate frequency matching between two emitters in separate devices and cryostats, a prerequisite for generating indistinguishable photons from remote quantum network nodes (Figure~\ref{fig5}e).
As target, we choose a SIL emitter that already hosts a characterized nuclear spin register~\cite{KunaLocalize25Nuc2025}.
The initial detuning between the two emitters is $\sim\SI{8}{\giga\hertz}$.
We use a wavemeter to track the excitation laser frequency (Figure~\ref{fig5}f).
Then, we Stark-tune the pillar emitter into resonance with the SIL emitter by adjusting the bias voltage.
When tuning close to resonance, we activate a PID feedback loop that adjusts the bias after each PLE scan to maintain the frequency match (Supplementary Figure~S10c).
This results in spectral overlap of both emitters (Figure~\ref{fig5}g).
Residual frequency fluctuations of the pillar emitter are tolerated, since the SIL emitter linewidth is about three times broader than that of the pillar emitter (\SI{100.5}{\mega\hertz} vs.\ \SI{34}{\mega\hertz}).
Note that this detuning of two emitters is comparable to the inhomogeneous distribution of V2 centers.
PLE scans of 7313 bulk and 155 pillar emitters in our samples yield standard deviations of $\sigma = \SI{13.2}{\giga\hertz}$ and \SI{10.9}{\giga\hertz}, respectively (Supplementary Fig.~S1c), consistent with the $\pm\SI{10}{\giga\hertz}$ reported for high-purity bulk 4H-SiC~\cite{nagyNarrowInhomogeneousDistribution2021}.

\section{Outlook}
In conclusion, we have suppressed spectral diffusion of single V2 centers in 4H-SiC nanopillars to show bulk-like spectral stability with nearly lifetime-limited emission.
This is achieved by controlling the charge environment with a nearby reverse-biased Schottky junction.
We introduced correlated PLE scans to quantify the spectral diffusion of the emitters.
Under reverse bias, we achieved drift rates below \SI{0.7}{\mega\hertz\per\second} between consecutive scans, comparable to those of bulk emitters.
These low drift rates enable active feedback control, which limits the overall spectral wandering to about \SI{40}{\mega\hertz}.
This spectral stability even surpasses that achieved with inversion-symmetric group-IV color centers integrated into diamond nanostructures~\cite{evansNarrowLinewidthHomogeneousOptical2016,rugarNarrowLinewidthTinVacancyCenters2020}.
Furthermore, we investigated numerically the local charge distribution of the emitters in presence of the Schottky junction and surface traps.
Bias-dependent band bending in the nanostructures reduces surface trap occupancy, leaving laser-induced charge fluctuations as the dominant remaining source of spectral diffusion.
Higher laser power increases the count rate but also induces additional spectral diffusion.
We mitigate this trade-off with conditional off-resonant repumping, applied only upon ionization, and moderate resonant laser power.
Since the V2 center's charge state is robust \cite{steidlSingleV2Defect2025}, such events are rare, allowing stable long-term operation (Supplementary Note~VII, Fig.~S10).
The stabilized emitter exhibits coherent spin control in nanostructures, demonstrated by Rabi chevron patterns and a free induction decay time of $T_2^* = \SI{1.59}{\micro\second}$.
We further used optical repumping energy as an additional control knob to tune the Stark response of the emitters.
We employed active feedback control to match the frequencies of two emitters in separate devices and cryostats, which were initially detuned by $\sim\SI{8}{\giga\hertz}$.

Suppressing spectral diffusion in nanostructures, as demonstrated here, positions color centers in silicon carbide as a leading platform for scalable quantum networks. What sets our approach apart from other methods for suppressing spectral diffusion~\cite{brevoordLargerangeTuningStabilization2025,machielseQuantumInterferenceElectromechanically2019} is that it combines electronic and photonic integration on a single scalable platform. The Schottky fabrication process we developed is technologically straightforward and can be applied after the nanophotonic structures are fabricated. This places electrodes in proximity to the nanostructures, giving direct control over the local charge environment while also allowing the emitter to be Stark tuned.

For multi-qubit quantum repeater nodes, the electrically stabilized emitter must be coupled to nearby nuclear spins within the nanophotonic structure via the hyperfine interaction (see Supplementary Note~IX).
Masked ion implantation enables the scalable integration of silicon carbide color centers into such structures~\cite{wornleScalableIntegrationSilicon2026}.
However, connecting many nodes is hindered by inhomogeneous broadening of solid-state emitters.
With the Stark tuning and active feedback control demonstrated here, each emitter can be tuned toward a common target frequency, similar to \cite{hrunskiElectricallyTunableTwophoton2026}.
In principle, this allows any pair of emitters to be brought into resonance, a key prerequisite for scaling to networks with many nodes.
Extending the compact hybrid electronic and photonic integration as presented here to structures with an engineered local density of optical states (LDOS) will lay the foundation for scalable quantum networks with multi-qubit nodes.
With spectral diffusion suppressed, single V2 centers in nanostructures can benefit from enhanced photon collection with single-mode waveguides~\cite{krumreinWaveguideintegratedColourCentres2026}, facilitating single-shot spin readout~\cite{irberRobustAllopticalSingleshot2021}.
In addition, automated active feedback can be implemented to further improve measurement stability, for example by stabilizing the laser frequency or the charge state of the emitter~\cite{LaserFPGA,yeFieldProgrammableGate2023}.
Here, an FPGA would continuously track the color center frequency and lock the resonant laser to it, while adjusting the bias voltage to keep multiple emitters on resonance with each other.
A Schottky device is well suited for this purpose because, as a majority-carrier device, it offers an inherently fast response~\cite{szePhysicsSemiconductorDevices2006}.

\section{Methods}
\subsection{Experimental setup}
\noindent All optical experiments were performed at cryogenic temperature $\approx$\SI{11}{\kelvin} (if not stated differently) in Montana Instruments cryostations.
A self-built confocal microscope was used to optically excite single V2 centers and detect only the red-shifted phonon sideband by using a sharp tunable long pass filter from Semrock (TLP01-995).
Charge state initialization is performed by off-resonant excitation via a \SI{730}{nm} repump (Cobolt 06-MLD730).
For resonant optical excitation we mainly used a mode-hop free continously tunable laser (\SIrange{880}{950}{nm}, Toptica CTL 900) and an external cavity tuneable diode laser (\SIrange{894}{920}{nm}, Toptica DL Pro), which both could be split and frequency shifted by $\approx$\SI{1}{GHz} by two separate AOMs from G\&H to address the A$_1$ and A$_2$ transitions selectively.
In this work, no magnetic field was applied.
Unless otherwise stated, we used an excitation power of \SI{4}{\nano\watt} for each of the A$_1$ and A$_2$ transitions, measured directly in front of the cryostat.
The used detectors are fibre-coupled superconducting nanowire single-photon detectors from Photon Spot and the emerged counting signal is collected by TimeTagger from Swabian Instruments.
Laser frequencies have been tracked using a wavemeter from HighFinesse.
The bias voltages are provided by multifunction I/O hardware from National Instruments and amplified by either a piezo actuator (x10) from Physik Instrumente or by a homebuilt x100 amplifier.
High resolution voltage-current characteristics and capacitance measurments were taken at the Institute of Semiconductor Physics in Stuttgart, Germany.
Data were acquired and analyzed using custom-written Python software.
The simulations were performed at room temperature, where numerical convergence of the drift-diffusion model is robust.
At the cryogenic operating temperature, nitrogen donors are thermally frozen out and free carriers are predominantly generated optically by the repump and resonant lasers.
The qualitative trends with surface trap density and bias are expected to persist.

\subsection{Silicon carbide samples}
\noindent The main sample used in this study initially had a \SI{10}{\micro\meter} epitaxial layer with a doping concentration of $[N_\mathrm{epi}] = \SI{7e13}{\per\cubic\centi\meter}$ on a 4H-SiC substrate with $[N_\mathrm{sub}] = \SI{1e17}{\per\cubic\centi\meter}$.
It has natural abundance of silicon (4.7 \% $^{29}$Si) and carbon (1.1 \% $^{13}$C) isotopes, which are spin $I = 1/2$ nuclei.
Samples were electron irradiated (\SI{20}{kGy}, \SI{5}{MeV}) and annealed at \SI{600}{\degree C} in vacuum.

Schottky contact formation next to nanopillars involves two separate electron beam lithography steps.
First, the nanopillars are defined in CSAR 62 via electron beam lithography.
A nickel mask was evaporated onto the developed surface.
The nickel mask is then transferred onto the SiC substrate by inductively coupled plasma reactive ion etching (ICP-RIE) using SF$_6$ and O$_2$ gases.
After the nanopillars have been formed, the etched surface is cleaned in Piranha solution and the upper surface is etched in an SF$_6$ plasma ($\sim$30nm).
The second step defines in 3.2um PMMA 950K the Schottky contact next to the pillars using automatic write field alignment (Auto ALWF) in the RAITH VOYAGER electron beam lithography system.
After the second lithography step, a stack of thin layer of chromium (Cr) and gold (Au) is deposited on the sample surface by electron beam evaporation (20/200\,nm).
The bottom ohmic contact is formed by the contact of silver paste with the highly doped SiC substrate.
More details about the fabrication process can be found in Supplementary Note I.

In the past, for the fabrication of the solid immersion lenses a gallium FIB machine was used.

\section{Data availability}
\noindent The data sets that support the findings of the work presented in the article and its supplementary information are available from the corresponding author upon request.

\section{References}
\bibliography{references}

\section{Acknowledgments}
\noindent P.K., J.U.H., and J.W. acknowledge support from the European Commission through the QuantERA project InQuRe (Grant agreements No. 731473, and 101017733).
T.S., J.U.H., V.V., and J.W. acknowledge support from the European Union's Horizon Europe research and innovation program through the SPINUS project (Grant agreement No. 101135699).
P.K. and J.W. acknowledge the German ministry of education and research for the project InQuRe (BMBF, Grant agreement No. 16KIS1639K).
J.W. acknowledge support from the European Commission for the Quantum Technology Flagship project QIA (Grant agreements No. 101080128, and 101102140), the German ministry of education and research for the project QR.X (BMBF, Grant agreement No. 16KISQ013) and Baden-Württemberg Stiftung for the project SPOC (Grant agreement No. QT-6).
J.W. also acknowledges support from the project Spinning (BMBF, Grant agreement No. 13N16219) and the German Research Foundation (DFG, Grant agreement No. GRK2642).
J.U.H. further acknowledges support from the Swedish Research Council under VR Grant No. 2020-05444 and Knut and Alice Wallenberg Foundation (Grant No. KAW 2018.0071).
The authors thank D. Liu, M. Eriksson, V. Bushmakin, A. Denisenko, R. Kolesov, C. Anderson, M. Bockstedte, and P. Ku for fruitful discussions and J. Körber and R. Wörnle for the pillar mask design.
We thank M. Wanitzek from IHT for the opportunity to take C-V-measurements and A. Paranjape for XPS analysis.

\section{Author contributions}
\noindent\textbf{Methodology:} A.H.D., T.S., V.V., J.W.
\textbf{Measurements:} T.S., A.H.D., P.K.
\textbf{Fabrication:} A.H.D., R.S.
\textbf{Sample preparation:} T.S., A.H.D., W.K., M.G., J.U.-H.
\textbf{Writing, reviewing \& editing:} T.S., A.H.D., V.V., J.W.
\textbf{Data analysis:} T.S., A.H.D., V.V.

\section{Competing interests}
\noindent The authors declare no competing interests.

\section{Additional information}
\noindent\textbf{Supplementary Information} The online version contains supplementary material available at 


\end{document}


\preprint{APS/123-QED}
\title{Supplementary Information: Electrical stabilization of surface-induced charge noise for optically integrated quantum repeater nodes}

\author{Adil Han Dogan}
\thanks{These two authors contributed equally to this work.}
\altaffiliation[Present address: ]{University of Michigan, Ann Arbor, Michigan, USA.}
\affiliation{3rd Institute of Physics, IQST, and Research Center SCoPE, University of Stuttgart, Stuttgart, Germany}

\author{Timo Steidl}
\thanks{These two authors contributed equally to this work.}
\affiliation{3rd Institute of Physics, IQST, and Research Center SCoPE, University of Stuttgart, Stuttgart, Germany}

\author{Pierre Kuna}
\affiliation{3rd Institute of Physics, IQST, and Research Center SCoPE, University of Stuttgart, Stuttgart, Germany}


\author{Rainer St\"ohr}
\affiliation{3rd Institute of Physics, IQST, and Research Center SCoPE, University of Stuttgart, Stuttgart, Germany}


\author{Wolfgang Knolle}
\affiliation{Department of Sensoric Surfaces and Functional Interfaces, Leibniz-Institute of Surface Engineering (IOM), Leipzig, Germany}

\author{Misagh Ghezellou}
\author{Jawad Ul-Hassan}
\affiliation{Department of Physics, Chemistry and Biology, Linköping
	University, Linköping, Sweden}

\author{J\"org Wrachtrup}
\affiliation{3rd Institute of Physics, IQST, and Research Center SCoPE, University of Stuttgart, Stuttgart, Germany}
\affiliation{Max Planck Institute of Solid State Research, Stuttgart, Germany}

\author{Vadim Vorobyov}
\email[]{v.vorobyov@pi3.uni-stuttgart.de}
\affiliation{3rd Institute of Physics, IQST, and Research Center SCoPE, University of Stuttgart, Stuttgart, Germany}


\maketitle

\section{Supplementary Note 1: Sample characterization}
\begin{figure*}[!ht]
	\centering
	\includegraphics[width=\textwidth]{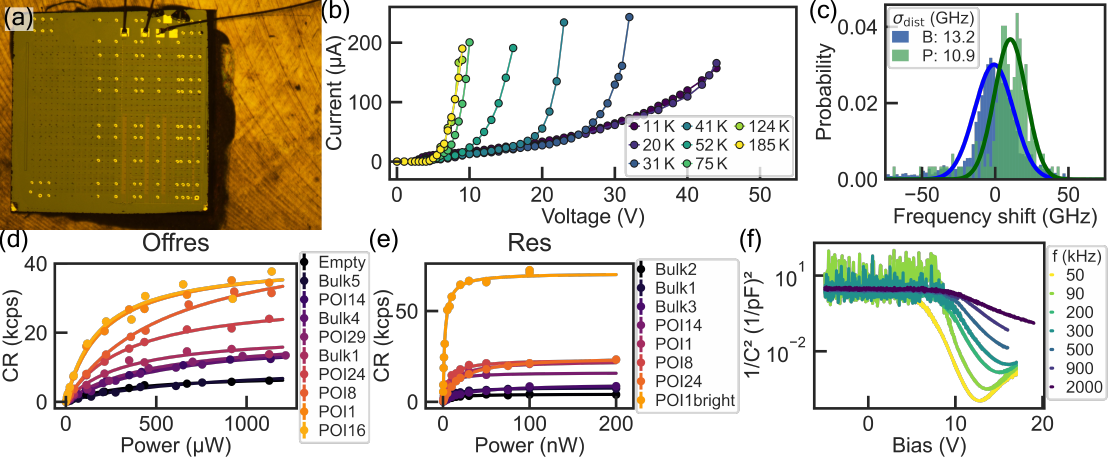}
	\caption{
		\textbf{(a)} Microscope image of the pillars and the electrode pattern, including the wire bonds to the PCB.
		\textbf{(b)} Current--voltage characteristics of the diode at temperatures ranging from room temperature to cryogenic temperatures.
		\textbf{(c)} Distribution of resonance frequencies from PLE scans on a twin sample without bias for bulk emitters (blue) and pillar-integrated V2 centers (green). Zero detuning corresponds to \SI{327.114}{\tera\hertz}.
		\textbf{(d)} Saturation curves under offresonant excitation.
		\textbf{(e)} Saturation curves under resonant excitation.
		\textbf{(f)} Room-temperature C--V measurements for various AC frequencies with a modulation amplitude of \SI{20}{\milli\volt}.
	}
	\label{figS1}
\end{figure*}

\noindent The sample contains nanopillars, half of which are additionally connected to electrodes (Supplementary Figure~\ref{figS1}a).
The electrodes are arranged in two configurations, horizontal and vertical with respect to the crystal $c$-axis.
The pillar diameters range from \SI{400}{\nano\meter} to \SI{1300}{\nano\meter}.
Most measurements were performed on pillars with diameters of $\sim$\SI{600}{\nano\meter}, which are expected to provide optimal optical properties~\cite{radulaskiScalableQuantumPhotonics2017}, as we also confirmed in room-temperature measurements.

\begin{figure*}[!ht]
	\centering
	\includegraphics[width=\textwidth]{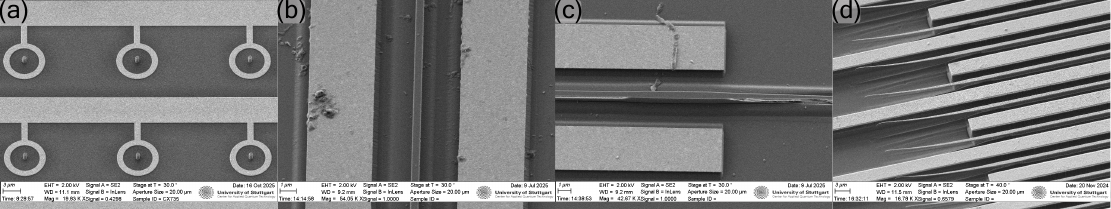}
	\caption{
		\textbf{(a)} Scanning electron microscope (SEM) image of a nanopillar array with a diameter of $\sim$\SI{1150}{\nano\meter} and a height of $\sim$\SI{3}{\micro\meter}. Nanopillars are enclosed by a Cr/Au Schottky contact.
		\textbf{(b)} Top view SEM image of a single-mode waveguide with a width of $\sim$\SI{500}{\nano\meter} and adjacent electrodes. Electrodes are only a few micrometers apart. Residual resist from the lithography process is visible on the surface.
		\textbf{(c)} Side view SEM image of a tapered triangular single-mode waveguide ($\sim$\SI{500}{\nano\meter} width) and adjacent electrodes at the bottom.
		\textbf{(d)} Side view SEM image of an array of tapered triangular single-mode waveguides ($\sim$\SI{500}{\nano\meter} width) and adjacent electrodes of different polarities at the same height. Note that the nickel hard mask is still present on the waveguides and electrodes, which is removed in the final device.
	}
	\label{figS1_SEM}
\end{figure*}

The nanofabrication of the hybrid electronic and photonic device involves multiple steps, including two electron-beam lithography processes, reactive ion etching, and metal deposition.
First, the nanopillars are defined in AR-P 6200.13 (CSAR 62) via electron beam lithography with a dose of \SI{400}{\micro\coulomb\per\square\centi\meter} and developed in AR 600-546.
The pillar mask includes markers for alignment of the subsequent electrode lithography.
After a 200-nm-thick nickel hard mask is deposited at a rate of 1 Angstrom per second, the pillars are etched into the SiC substrate using an inductively coupled plasma reactive ion etching (ICP-RIE) process with SF6 and O2 gases with a flow of \SI{3}{\sccm} and \SI{1}{\sccm}, respectively, combined with an Ar flow of \SI{12}{\sccm}.
The pressure is set to be \SI{7.5}{\milli\Torr}.
The capacitively coupled plasma (CCP) and inductively coupled plasma (ICP) powers are \SI{72}{\watt} and \SI{200}{\watt}, respectively, and the substrate temperature is maintained at \SI{-10}{\celsius}.
The etch rate is \SI{265}{\nano\meter\per\minute}.
The nickel hard mask is removed in nitric acid and subsequently, the sample is cleaned in a piranha solution.
Before continuing with the electrode fabrication, the sample is etched in a pure SF6 plasma for \SI{30}{\second} with a flow of \SI{40}{\sccm}, a pressure of \SI{7}{\milli\Torr}, and CCP and ICP power of \SI{0}{\watt} and \SI{100}{\watt}, respectively.
In a second electron-beam lithography step, the electrodes are defined in \SI{3.2}{\micro\meter} thick PMMA 950K resist (AR-P 672.11) with a dose of \SI{1400}{\micro\coulomb\per\square\centi\meter}.
The previously patterned markers are used as reference for aligning the write field.
Therefore, the EBL system (RAITH VOYAGER) scans the markers and automatically judges the center of the marker from the recorded intensity gradients (Auto ALWF).
The Auto ALWF is a corner stone in our deterministic positioning of electrical structures in nanophotonic devices.
Stitching of write fields is carefully avoided by a separate patterning step with displaced write fields.
After the development of the resist and subsequent oxygen plasma cleaning, a \SI{20}{\nano\meter} chromium adhesion layer and a \SI{200}{\nano\meter} gold layer are deposited via electron-beam evaporation at a pressure of \SI{1.2e-6}{\milli\bar} and a deposition rate of \SI{1}{\angstrom\per\second}.
Lift-off is performed under gentle sonication.
This fabrication process provides precise control over the device geometry, with the electrodes deterministically positioned both laterally and vertically.
It is compatible with a wide range of nanophotonic structures, enabling hybrid electronic and photonic integration beyond nanopillars (Supplementary Figure~\ref{figS1_SEM}).
Note that electrodes deposited before the final etching step need to be protected from the etch plasma, which is achieved by a subsequent nickel deposition after the chromium and gold layers.
This nickel layer is removed after the final etching step in nitric acid, leaving the chromium and gold electrodes intact.

In total, more than 390 pillars were optically investigated.
Since V2 centers are created stochastically by electron irradiation, only a fraction of the pillars host an emitter with enhanced photon collection efficiency.
The yield could be increased by higher irradiation doses or by masked ion implantation.
Fast broadband PLE scans of 7313 bulk and 155 pillar emitters reveal a Gaussian-like inhomogeneous distribution of resonance frequencies with standard deviations of $\sigma = \SI{13.2}{\giga\hertz}$ and \SI{10.9}{\giga\hertz}, respectively (Supplementary Figure~\ref{figS1}c).
Compared to the bulk center frequency of \SI{327.114}{\tera\hertz}, the pillar distribution is shifted by $\sim$\SI{10}{\giga\hertz}, likely due to strain.
Saturation measurements of the integrated emitters under off-resonant and resonant excitation are shown in Supplementary Figures~\ref{figS1}d and~\ref{figS1}e, respectively, and form the basis of the box plots in the main text.
Confocal scans showing the locations of the most promising emitters, in addition to POI1 discussed in the main text, are presented in Supplementary Figure~\ref{figS2}.
Note that all confocal images are mirrored relative to the corresponding microscope images due to a mirror inversion in the confocal imaging path.
Finally, we characterized the sample electrically.
The current--voltage characteristics confirm diode behavior, and C--V measurements were performed at different temperatures and AC frequencies (Supplementary Figures~\ref{figS1}b and~\ref{figS1}f).

\begin{figure*}[!ht]
	\centering
	\includegraphics[width=\textwidth]{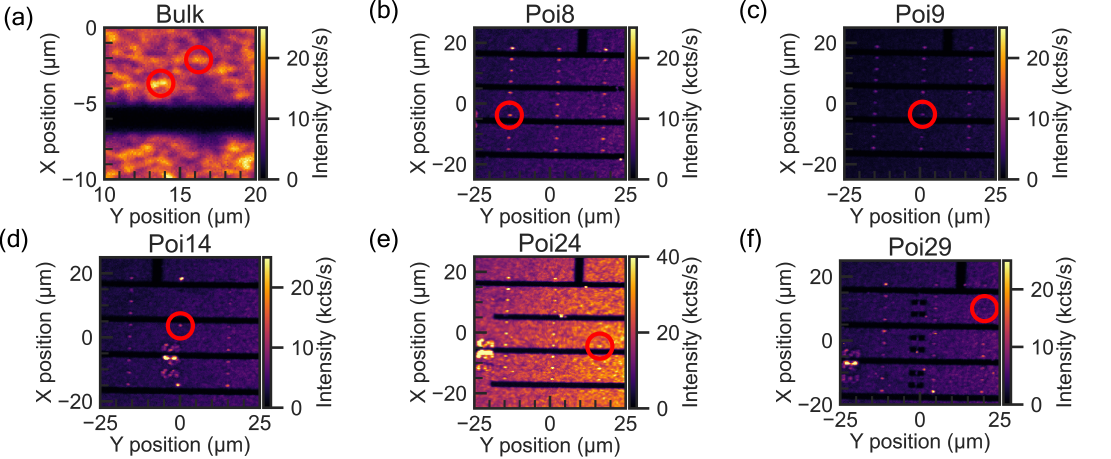}
	\caption{
		\textbf{(a)}-\textbf{(f)} Confocal scans showing the locations (red circles) of the emitters investigated in this study.
	}
	\label{figS2}
\end{figure*}

\begin{figure*}[!ht]
	\centering
	\includegraphics[width=\textwidth]{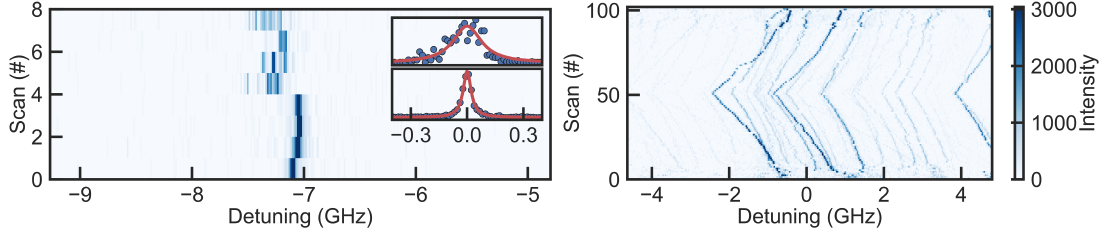}
	\caption{
		\textbf{(a)} PLE scans of a bulk emitter at \SI{0}{\volt} and \SI{-30}{\volt}, confirming the operation of the Schottky diode.
		Fits yield linewidths of \SI{183.0}{\mega\hertz} without bias and \SI{50.5}{\mega\hertz} under reverse bias (depleted).
		\textbf{(b)} Quadratic Stark tuning of multiple bulk emitters during a bias sweep from \SI{0}{\volt} to \SI{-100}{\volt} (perpendicular electrode configuration).
	}
	\label{figS1-3}
\end{figure*}

\noindent Supplementary Figure~\ref{figS1-3} shows additional PLE scans of bulk emitters that illustrate the performance of the Schottky contact.
Consistent with previous reports~\cite{steidlSingleV2Defect2025}, the PLE linewidths of the bulk emitters narrow under applied bias.
In addition, the bulk emitters exhibit quadratic Stark shifts, as expected for the perpendicular electrode configuration used in these measurements.

\newpage
\section{Supplementary Note 2: Numerical simulation of the depletion zone and surface charges}

\begin{table}[H]
	\centering
	\caption{Parameter values used for the simulation of depletion zone and electric field:}
	\begin{tabular}{|  c |  c |  c |}
		Parameter                    & Value ($@$\SI{15}{K})           & Unit                  \\
		\hline\hline
		Workfunction (Au)            & 5.1                             & eV                    \\
		\hline
		Workfunction (Cr)            & 4.5                             & eV                    \\
		\hline
		Band gap (4H-SiC)            & 3.23                            & eV                    \\
		\hline
		Refractive index             & 2.588                           & 1                     \\
		\hline
		Electron affinity            & 3.24                            & eV                    \\
		\hline
		Doping concentration (epi)   & 7e13                            & cm$^{-3}$             \\
		\hline
		Doping concentration (wafer) & 1e17                            & cm$^{-3}$             \\
		\hline
		Eff. density of states, VB   & 2.7885e23                       & m$^{-3}$              \\
		\hline
		Eff. density of states, CB   & 1.8881e23                       & m$^{-3}$              \\
		\hline
		Electron mobility (epi)      & 237.02                          & m$^2$V$^{-1}$s$^{-1}$ \\
		\hline
		Electron mobility (wafer)    & 29.556                          & m$^2$V$^{-1}$s$^{-1}$ \\
		\hline
		Effective mass (e)           & 3.6578e-31                      & kg                    \\
		\hline
		Effective mass (h)           & 2.4083e-30                      & kg                    \\
		\hline
		$E_{\text{trap,0}}$          & $(E_{\text{V}}+E_{\text{C}})/2$ & eV                    \\
		\hline
		$\sigma_{\text{trap}}$       & 0.333                           & eV                    \\
		\hline
	\end{tabular}
	\label{tab1}
\end{table}
\noindent To simulate the depletion zone and surface charges, we modeled a 2D cross-section of the pillar and electrode geometry using the COMSOL Semiconductor Module, with the material parameters listed in Table~\ref{tab1}.
The model includes the work functions of the metal contacts, the band gap and electron affinity of 4H-SiC, the doping concentrations and carrier mobilities of the epitaxial layer and the substrate, and the effective densities of states and effective masses of electrons and holes.
This allows us to model the carrier distribution and the electric field within the device.
While we examined the temperature dependence of individual parameters separately, the full device simulations were performed at room temperature, where numerical convergence of the drift-diffusion model is robust.
At cryogenic temperatures combined with surface trap densities, simulations in both COMSOL and TCAD software did not converge reliably.
Nitrogen donors are thermally frozen out at the cryogenic operating temperature, and free carriers are predominantly generated optically by the repump and resonant lasers.
The absolute values obtained from the simulations should therefore be regarded as approximate.
However, the qualitative trends with surface trap density and bias are expected to persist at low temperature, and they agree with our experimental observations.

\begin{figure*}[!ht]
	\centering
	\includegraphics[width=\textwidth]{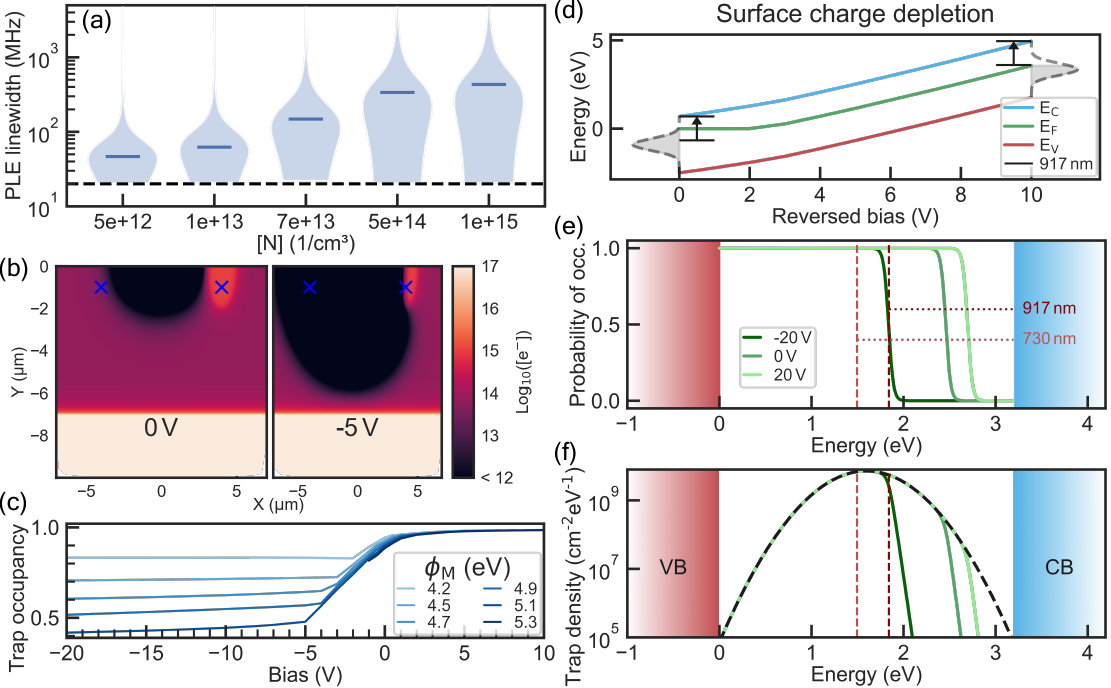}
	\caption{
		\textbf{(a)} Monte Carlo simulation of PLE line broadening of a V2 center caused by fast charge fluctuations of nearby free electrons, for different initial nitrogen doping concentrations.
		The blue bars show the median PLE linewidths, and the black dashed line indicates the lifetime-limited (Fourier-limited) linewidth.
		\textbf{(b)} 2D COMSOL simulation of the charge carrier concentration for two bias settings.
		In both cases, an island of excess electrons, as induced by strong off-resonant excitation, is added to locally distort the depletion zone.
		Blue crosses mark bulk positions at the same distance from the electrode.
		\textbf{(c)} Simulated occupancy of all surface traps for a surface trap density of \SI{1e10}{\per\square\centi\meter} and different Schottky metals, with the work function swept from \SI{4.2}{\electronvolt} to \SI{5.3}{\electronvolt}.
		\textbf{(d)} Band diagram at the pillar surface for different bias voltages.
		The shift of $E_\mathrm{C}$ and $E_\mathrm{V}$ relative to $E_\mathrm{F}$ changes the occupation of the surface states.
		The photon energy of the resonant laser is indicated to identify which charge traps contribute to the photo-induced dynamics.
		\textbf{(e)} Fermi level position at room temperature for different bias voltages.
		\textbf{(f)} Surface trap occupancy for different bias voltages, derived from the Fermi level position in (e) and assuming a Gaussian distribution of trap energies centered at midgap.
	}
	\label{figS4}
\end{figure*}

Supplementary Figures~\ref{figS4}d show the simulated band structure of the device under different bias conditions.
The bias shifts the Fermi level relative to the conduction and valence bands, thereby changing the occupancy of the surface traps.
Depending on the excitation laser energy, different surface traps can be populated or depopulated, which alters the charge distribution and electric field within the device.
Supplementary Figure~\ref{figS4}c shows the voltage-dependent trap occupancy for a surface trap density of 1e10 cm$^{-2}$ as a function of the work function of the Schottky metal.
For low surface trap densities, as we assume for our device, the work function has a stronger influence.
Metals with high work functions, such as gold ($\sim$\SI{5.1}{\electronvolt}), strongly deplete the surface traps, whereas metals with lower work functions ($<\SI{4.5}{\electronvolt}$), such as aluminum or titanium, are less effective.

Prolonged or intense off-resonant illumination can significantly increase the local density of free carriers, which locally distorts the depletion zone and modifies the electric field distribution within the device (Supplementary Figure~\ref{figS4}b).
This noticeably affects the tuning response of emitters close to the illuminated region.

\newpage
\section{Supplementary Note 3: Monte-Carlo simulation of charge dynamics}
\begin{figure*}[!ht]
	\centering
	\includegraphics[width=\textwidth]{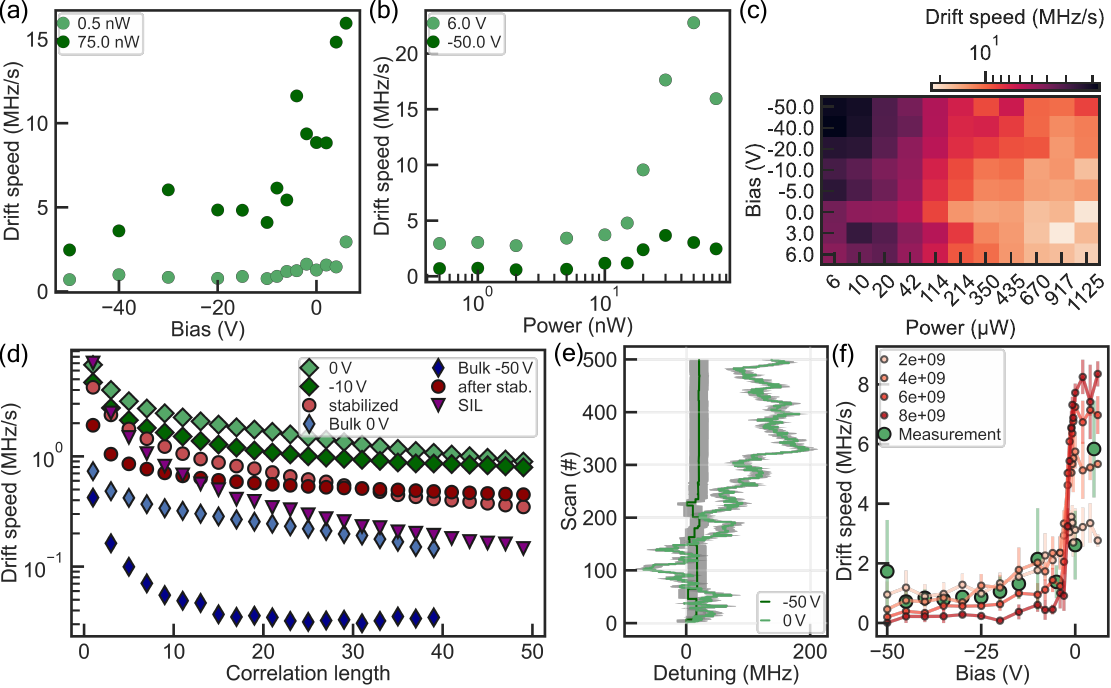}
	\caption{
		\textbf{(a)}, \textbf{(b)} Line cuts through the data of Fig.~2d in the main text.
		\textbf{(c)} Extracted drift rates for different combinations of bias voltage and off-resonant power of the initial repump pulse.
		\textbf{(d)} Data from Fig.~2d of the main text converted to drift rates.
		\textbf{(e)} Monte Carlo simulation of a V2 center in the center of a \SI{600}{\nano\meter} pillar with a surface state density of \SI{6e9}{\per\square\centi\meter}, Gaussian-distributed around midgap.
		Random trapping and detrapping of charges in these states changes the effective Stark shift and thereby the emitter's resonance frequency from scan to scan.
		The shaded area indicates an assumed linewidth of \SI{30}{\mega\hertz}.
		Simulations were performed for multiple bias voltages; only \SI{0}{\volt} and \SI{-50}{\volt} are shown.
		\textbf{(f)} Drift rates extracted from the simulations in (e) as a function of bias voltage (red), compared to the measured data from Fig.~2b of the main text (green).
	}
	\label{figS3}
\end{figure*}

\noindent We performed Monte Carlo simulations to study how free electrons and charge dynamics affect a V2 center in a \SI{600}{\nano\meter} pillar.
The simulations account for a low initial nitrogen doping concentration, the effective number of surface charges (those that interact with the resonant laser via one-photon processes), their random spatial distribution, and their switching dynamics.
In each run, the surface charges change their configuration with a given probability.
The resulting electric field at the position of the V2 center is calculated and converted into a shift of the optical transition frequency using the Stark tuning coefficients.
For each bias voltage, we performed 500 runs (Supplementary Figure~\ref{figS3}e) and extracted the line stability analogously to the experimental procedure.
Supplementary Figure~\ref{figS3}f compares the simulated drift rates with the experimental data from the main text.

A second Monte Carlo simulation (Supplementary Figure~\ref{figS4}a) addresses fluctuating free charges in the bulk surroundings of the V2 center.
Assuming complete ionization of the dopants by the laser excitation, we study the influence of the initial nitrogen doping concentration.
Higher doping concentrations lead to stronger fluctuations of the local electric field and thus to a broader optical linewidth.
At doping concentrations of \SI{1e13}{\per\cubic\centi\meter} and below, the fluctuations become negligible and the mean linewidth approaches the Fourier limit.
At higher concentrations, the mean linewidth approaches \SI{100}{\mega\hertz}, with strong fluctuations up to GHz-scale broadening, as typically observed in HPSI material~\cite{CheckProbe2025}.

\newpage
\section{Supplementary Note 4: Identification of surface charge density}
\noindent As discussed in the main text, the plausible range of the surface trap density can be estimated from Fig.~3c, where the dashed lines indicate its bounds:
$\SI{2e9}{\per\square\centi\meter} < N_\mathrm{t} < \SI{2e10}{\per\square\centi\meter}$.
To narrow this range, we simulated the effective trap occupancy in COMSOL for a wide range of surface trap densities while sweeping the bias from \SI{+50}{\volt} to \SI{-50}{\volt}.
These results served as input for the Monte Carlo simulations of the charge dynamics near the V2 center.
Comparing the simulated and measured bias dependence of the drift rate, we find the best agreement for $N_\mathrm{t}$ between \SI{4e9}{\per\square\centi\meter} and \SI{8e9}{\per\square\centi\meter}.
We refrain from stating a single value, since the surface trap density may vary between samples and fabrication runs, and since uncertainties in both measurement and simulation, in particular the unknown energy distribution of the traps, limit the precision of this estimate.

The effective surface trap occupancy shown in Fig.~3e of the main text is calculated from the Fermi--Dirac distribution and the energy distribution of the traps within the band gap, using the Fermi level positions at the surface obtained from the COMSOL simulations.
The trap occupacy $f_{\mathrm{t}}$ is the fraction of traps ($f_{\mathrm{t}} = \frac{N_{\mathrm{t,0}}}{N_{\mathrm{max},0}}$) that are filled with charge carriers.
$N_{\mathrm{max}}$ is the maximum number of available traps within the bandgap:
\begin{align}
	N_{\mathrm{max},0} & = \int_{E_\mathrm{V}}^{E_\mathrm{C}} D_\mathrm{t}(E) \, dE                             \\
	D_\mathrm{t}(E)    & = \frac{N_t}{\sigma\sqrt{2\pi}} \, \exp{\left(-\frac{(E-E_{t,0})^2}{2\sigma^2}\right)}
\end{align}
For $\sigma \ll E_\mathrm{C} - E_\mathrm{V}$, the Gaussian distribution is well-contained within the bandgap and the integral can be evaluated accurately ($N_{\mathrm{max},0} \approx N_t$).
The effective number of filled traps $N_{\mathrm{t,eff}}$ can be calculated by integrating the product of the trap density and the Fermi-Dirac occupancy function over the bandgap:
\begin{equation}
	N_{\mathrm{t,0}} = \int_{E_\mathrm{V}}^{E_\mathrm{C}} D_\mathrm{t}(E) f_\mathrm{FD}(E,E_\mathrm{F}) \, dE
\end{equation}
where $f_\mathrm{FD}(E,E_\mathrm{F}) = \frac{1}{1 + \exp{\left(\frac{E - E_\mathrm{F}}{k_\mathrm{B}T}\right)}}$ is the Fermi-Dirac distribution function with Fermi energy $E_\mathrm{F}$, Boltzmann constant $k_\mathrm{B}$, and temperature $T$.
This calculation considers traps across the full band gap.
In practice, however, the laser can only optically address traps within a limited energy range, so the effective occupancy of the optically active traps may differ.
Using a laser with photon energy $E_{\lambda}$, the effective trap occupancy $f_{\mathrm{t,eff}}$ can be calculated by:
\begin{align}
	f_{\mathrm{t,eff}}   & = \frac{N_{\mathrm{t,eff}}}{N_{\mathrm{max,eff}}}                                                    \\
	N_{\mathrm{max,eff}} & = \int_{E_\mathrm{C}-E_{\lambda}}^{E_\mathrm{C}} D_\mathrm{t}(E) \, dE                               \\
	N_{\mathrm{t,eff}}   & = \int_{E_\mathrm{C}-E_{\lambda}}^{E_\mathrm{C}} D_\mathrm{t}(E) f_\mathrm{FD}(E,E_\mathrm{F}) \, dE
\end{align}

\newpage

\begin{figure}[H]
	\centering
	\includegraphics[width=0.5\textwidth]{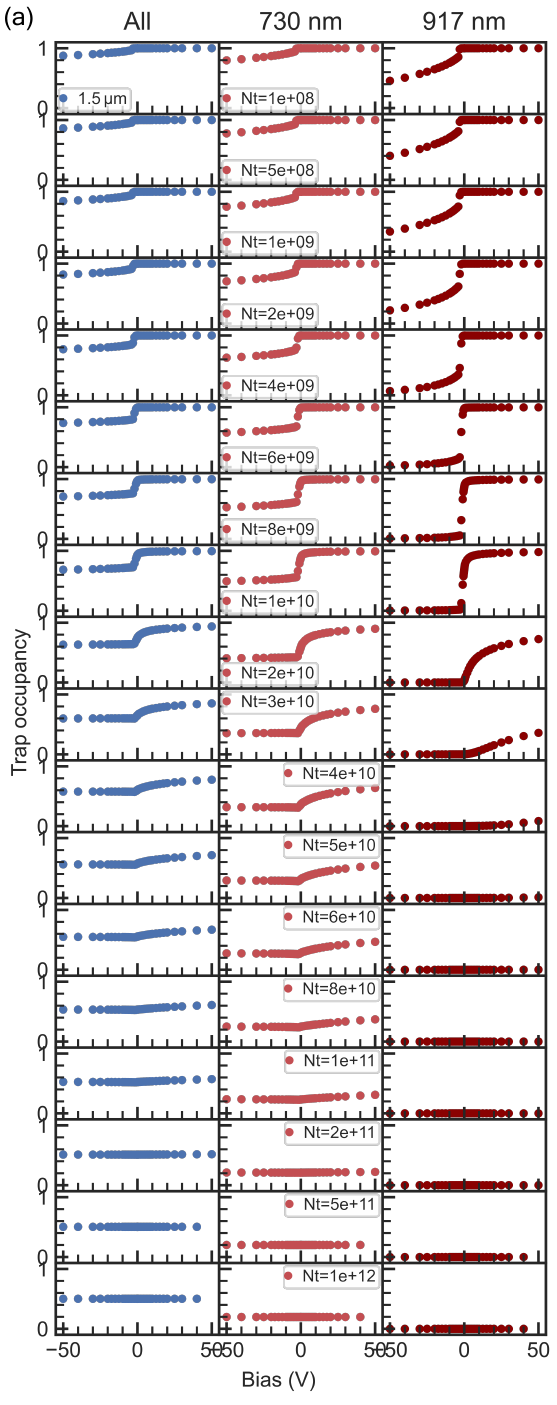}
	\caption{
		Simulated voltage-dependent trap occupancy for a wide range of surface trap densities, used to estimate the trap density from the shape of the bias dependence.
		Rows correspond to different surface trap densities.
		Columns show the occupancy of different subsets of traps, selected by their energy distance to the conduction band and thus by whether they can be addressed by the resonant or off-resonant laser (see main text).
	}
	\label{figS5}
\end{figure}

\newpage

\section{Supplementary Note 5: XPS measurements}
\begin{figure*}[!ht]
	\centering
	\includegraphics[width=\textwidth]{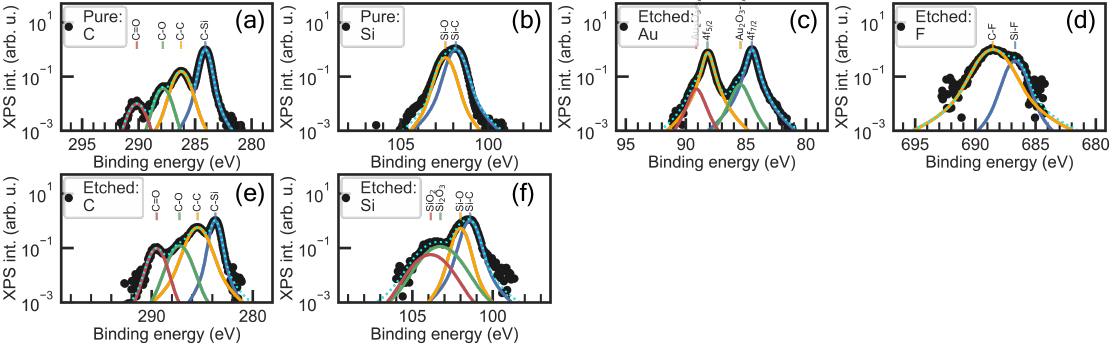}
	\caption{
		\textbf{(a)},\textbf{(b)} Unprocessed bulk 4H-SiC reference sample.
		\textbf{(c)}--\textbf{(f)} RIE-etched sample with pillars and electrodes.
		The most relevant core-level spectra (e.g., C~1s and Si~2p) are shown, with features labeled by their attributed chemical species.
		Gold \textbf{(c)} and fluorine \textbf{(d)} signals were not observed on the unprocessed sample.
	}
	\label{figS6}
\end{figure*}

\noindent To analyze the surface composition and chemical states, we performed X-ray photoelectron spectroscopy (XPS) and compared the processed sample with an unprocessed reference sample to assess the impact of fabrication on the surface termination.
The spectra of the unprocessed sample (Supplementary Figure~\ref{figS6}a,b) show the characteristic Si--C peaks of bare silicon carbide in both the Si~2p and C~1s regions.
In addition, peaks attributed to surface oxides (Si--O, C--O/C=O) and adventitious carbon (C--C) are present.
On the processed sample, gold and gold oxide signals originate from the nearby Schottky electrodes (Supplementary Figure~\ref{figS6}c).
Fluorine-related peaks (C--F, Si--F; Supplementary Figure~\ref{figS6}d) indicate residues left by the RIE plasma.
Furthermore, the spectra of the etched sample show a significant increase in the surface oxide peaks as well as the formation of silicon dioxide (Supplementary Figure~\ref{figS6}e,f).

\newpage

\section{Supplementary Note 6: Repump power and duration sweep}

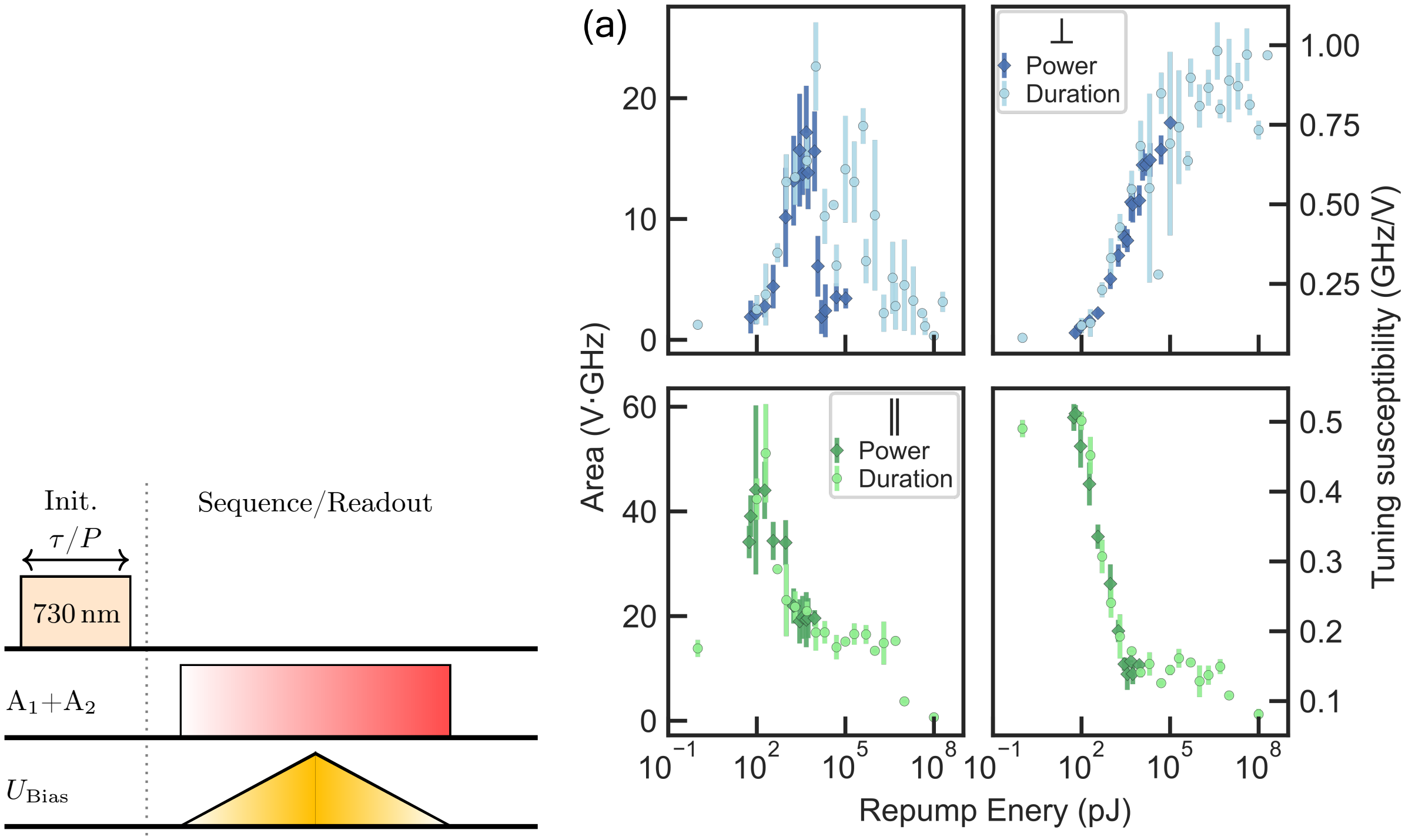
\begin{figure}[!ht]
	\centering
	\begin{tikzpicture}[scale=1.] 
		\clip (-3,-2) rectangle (3,2);

		\coordinate (P10) at (-3.,-1.9); 
		\coordinate (P11) at (-3.,-.9);
		\coordinate (P12) at (-3.,.1);
		\coordinate (P13) at (-3.,1.1);

		\coordinate (P20) at (3,-1.9); 
		\coordinate (P21) at (3,-.9);
		\coordinate (P22) at (3,.1);
		\coordinate (P23) at (3,1.1);

		\coordinate (T10) at (-3.1,-1.5); 
		\coordinate (T11) at (-3.1,-.5);
		\coordinate (T12) at (-2.8,.5);
		\coordinate (T13) at (-3.15,1.5);

		\draw[normal, dotted] (-1.4,-2) -- (-1.4,2);

		\coordinate (P0) at (-1.6,0.1);
		\draw[interface, opacity=1] (P0) -- ($(P0)+(0,0.8)$) -- ($(P0)+(-1.2,0.8)$) -- ($(P0)+(-1.2,0.)$);
		\fill[orange!20] (P0) --($(P0)+(0,0.8)$) -- ($(P0)+(-1.2,0.8)$) -- ($(P0)+(-1.2,0.)$) -- cycle;
		\draw[thick, <->] ($(P0)+(0,1)$) -- ($(P0)+(-1.2,1)$);
		\node[anchor=south] at ($(P0)+(-1.2/2,0.95)$) {\small $\tau$/$P$};

		\coordinate (P0) at (-1.,-.9);
		\draw[interface] (P0) -- ($(P0)+(0,0.8)$) -- ($(P0)+(3,0.8)$) -- ($(P0)+(3,0.)$);
		\shade[left color=red!0, right color=red!70] (P0) rectangle ($(P0)+(3,0.8)$);
		\coordinate (P0) at (-1.,-1.9);
		\draw[interface] (P0) -- ($(P0)+(1.48,0.8)$) -- ($(P0)+(1.48,0.)$);
		\draw[interface] ($(P0)+(1.52,0.)$) -- ($(P0)+(1.52,0.8)$) -- ($(P0)+(3,0.)$);
		\shade[left color=yellow!0, right color=yellow!50!orange] (P0) -- ($(P0)+(1.5,0.8)$) -- ($(P0)+(1.5,0.)$) -- cycle;
		\shade[left color=yellow!50!orange, right color=yellow!0] ($(P0)+(1.5,0.)$) -- ($(P0)+(1.5,0.8)$) -- ($(P0)+(3,0.)$) -- cycle;

		\draw[interface] (P10) -- (P20);
		\draw[interface] (P11) -- (P21);
		\draw[interface] (P12) -- (P22);

		\node[anchor=west] at (T10) {$U_{\text{Bias}}$};
		\node[anchor=west] at (T11) {A$_1$+A$_2$};
		\node[anchor=west] at (T12) {730$\,$nm};

		\node[anchor=north] at (-2.25,2) {Init.};
		\node[anchor=north] at (0.5,2) {Sequence/Readout};
	\end{tikzpicture}
	\quad
	\includegraphics[]{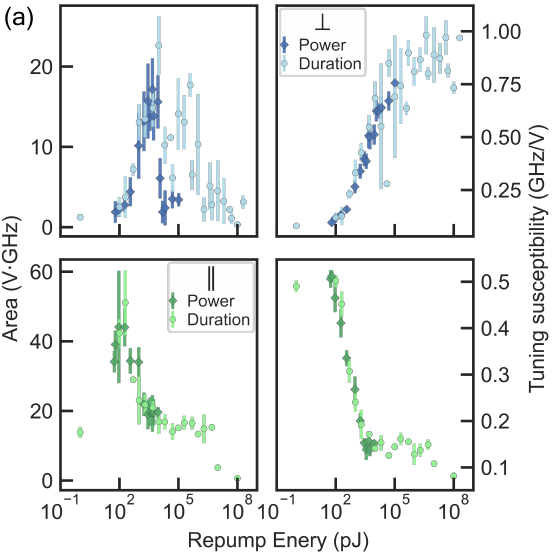}
	\caption{
		\textbf{(a)} Hysteresis analysis of PLE scans for two pillars in regions with different electrode orientations (top, blue; bottom, green).
		Left: enclosed hysteresis area. Right: Stark tuning susceptibility.
		Light-colored dots indicate a variation of the repump pulse duration, dark-colored diamonds a variation of the repump laser power.
	}
	\label{figS7}
\end{figure}

\newpage

\section{Supplementary Note 7: Long-term stability}

\begin{figure}[!ht]
	\centering
	\includegraphics[width=\textwidth]{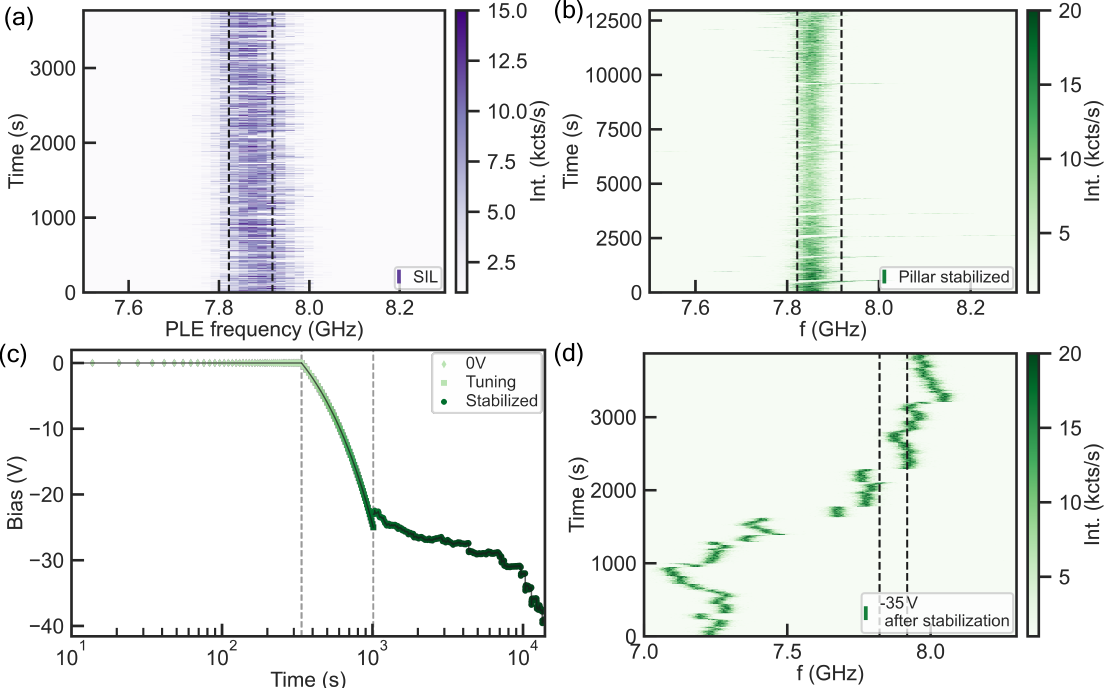}
	\caption{
		\textbf{(a)} Long-term PLE measurement of the SIL emitter in the second sample, showing a linewidth of approximately \SI{100}{\mega\hertz} (black dashed lines).
		\textbf{(b)} Long-term PLE measurement of the pillar emitter with active feedback tuning onto the SIL center frequency.
		Occasional larger jumps outside the SIL linewidth are corrected within a few scans.
		Owing to its narrower linewidth (\SI{34}{\mega\hertz}), the pillar emitter tolerates small deviations without losing spectral overlap.
		\textbf{(c)} Voltage applied to the Schottky electrodes in the three regimes, unbiased (\SI{0}{\volt}), tuning, and stabilization, corresponding to Fig.~5f of the main text.
		\textbf{(d)} Long-term stability of the pillar emitter after active feedback tuning. A slow drift and occasional jumps are observed again.
	}
	\label{figS8}
\end{figure}

\newpage
\section{Supplementary Note 8: Spin measurements and strain analysis}

The Rabi chevron pattern shown in Fig.~5c of the main text is fitted with the analytical model~\cite{RabiChevron2022}:
\begin{align}
	P                   & = P0 + A \cdot (\Omega_0 / \Omega_{\text{eff}})^2 \cdot \sin{(0.5 \cdot \Omega_{\text{eff}} \cdot t)}^2 \cdot \exp{(-t / \tau)} \\
	\Delta              & = 2 \cdot \pi \cdot (f - f0)                                                                                                    \\
	\Omega_{\text{eff}} & = \sqrt{\Omega_0^2 + \Delta^2}
\end{align}
with $f_0$ being the center frequency of the transition, $\Omega_0$ the Rabi frequency, $t$ the pulse duration, $\tau$ the decay time, and $A$ and $P0$ the amplitude and offset, respectively.
The fit yields $f_0 = \SI{74.46}{\mega\hertz}$, $\Omega_0 = \SI{12.6}{\mega\hertz}$, and $\tau = \SI{2.26}{\micro\second}$.
Although multiple transitions may be present, we fit a single transition, since a second transition is not resolved in the measurement.
This assumption is supported by low-power ODMR measurements, in which a second transition is likewise not clearly resolved.

\begin{figure}[!ht]
	\centering
	\includegraphics[width=\textwidth]{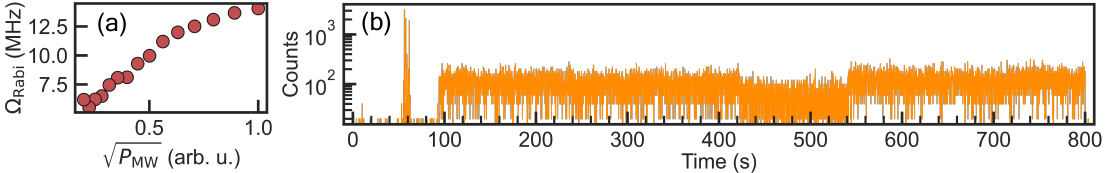}
	\caption{
		\textbf{(a)} Rabi oscillation frequency dependence on the driving power.
		\textbf{(b)} Photon count time trace during a Rabi measurement: following the initial PLE scans, the count rate stays nearly constant, without significant spectral jumps or ionization events.
	}
	\label{figS9}
\end{figure}

The \SI{0}{V} bias point in the PLE is about \SI{25}{GHz} red shifted to the bulk center frequency which might be the first indication of the initial strain tuning.
Also, the pulsed ODMR measurement at zero bias revealed a shift of approximately \SI{3}{MHz}.
Using known ZPL and ZFS strain sensitivities~\cite{Krumrein2024Precise,Udvarhelyi2020}, we can estimate the strain components in the pillar by solving a linear system of equations.
Solving these equations yields strain components of $\epsilon_{\parallel} \approx \SI{-0.79}{\permil}$ (along the pillar axis) and $\epsilon_{\perp} \approx \SI{0.20}{\permil}$.

\begin{figure}[!ht]
	\centering
	\includegraphics[]{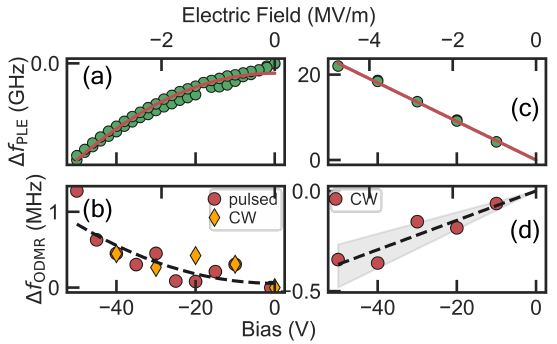}
	\caption{
		\textbf{(a)} Quadratic PLE shift as a function of applied bias to the perpendicular Schottky electrodes.
		\textbf{(b)} Quadratic ODMR shift as a function of applied bias to the perpendicular Schottky electrodes.
		\textbf{(c)} Linear PLE shift as a function of applied bias to the parallel Schottky electrodes.
		\textbf{(d)} Linear ODMR shift as a function of applied bias to the parallel Schottky electrodes.
	}
	\label{figS10}
\end{figure}

Applying a bias to the Schottky electrodes induces an additional shift of the ODMR frequency.
Supplementary Figure~\ref{figS10}b shows this shift for pulsed and CW measurements with perpendicular electrodes, and Supplementary Figure~\ref{figS10}d for CW measurements with parallel electrodes.
The effective electric field at the emitter is estimated from the corresponding PLE shift (Supplementary Figure~\ref{figS10}a,c).
The black dashed line are linear fits to the data, where Stark coefficients are extraced to be $\SI{0.128+-0.012}{Hz/(kV/m)^2}$ for the perpendicular configuration and $\SIrange{-60}{-109}{Hz/(kV/m)}$ for the parallel configuration, similar to reported values \cite{Krumrein2024Precise,schellerQuantumenhancedElectricField2025,yamazakiQuantumElectrometrySilicon2026}.
The gray shaded area indicates the range of expected ODMR shifts based on the error in the estimated electric field from varying reported Stark coefficients.
The ODMR shift range calculated from the estimated field covers the measured shift.
Remaining deviations can be attributed to the different number of repump pulses in the ODMR and PLE sweeps, which alters the effective electric field at the emitter (see main text).
Piezoelectrically induced strain from Schottky junctions has also been reported in SiC~\cite{Yang2024piezostrainschottky}; however, this effect is expected to be small in our case and cannot account for the observed shifts.

\newpage
\section{Supplementary Note 9: Nuclear spin coupling}
\begin{figure}[!ht]
	\centering
	\includegraphics[width=0.5\textwidth]{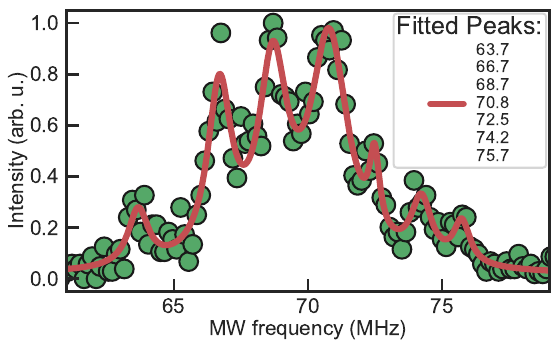}
	\caption{
		\textbf{(a)} Hyperfine resolved ODMR spectrum on a pillar emitter coupled to multiple nearby nuclear spins.
	}
	\label{figS11}
\end{figure}

For one pillar, we measured a hyperfine-resolved ODMR spectrum (Supplementary Figure~\ref{figS11}).
The observed splittings suggest that the V2 center is coupled to multiple nuclear spins with hyperfine coupling strengths $A_\mathrm{zz}$ between \SI{1.7}{\mega\hertz} and \SI{4.8}{\mega\hertz}~\cite{HesselmeierQudit}, although we have not yet identified the individual nuclear spins.
Characterizing this nuclear spin environment in more detail is a natural next step toward multi-qubit protocols.

\newpage

\section{Supplementary Note 10: Appendix: Boxplot construction}
In the main text, we use box plots to summarize the saturation data and the spectral stability of multiple pillar emitters.
The left and right edges of each box mark the first ($Q_1$) and third ($Q_3$) quartiles, so that the box contains the central \SI{50}{\percent} of the data, and its length equals the interquartile range, $\mathrm{IQR} = Q_3 - Q_1$.
The line inside the box marks the median, and the cross marks the mean.
The whiskers extend to the most extreme data points within $1.5\,\mathrm{IQR}$ of the box edges, i.e., within $[Q_1 - 1.5\,\mathrm{IQR},\, Q_3 + 1.5\,\mathrm{IQR}]$.
Data points outside this range are considered outliers and are shown as circles.
\begin{figure}[!ht]
	\begin{tikzpicture}[
			>=stealth,
		]
		\begin{axis}[
				width=9.398cm,
				height=5.808cm,
				ymin=0, ymax=4,
				xmin=-5, xmax=120,
				axis x line=bottom,
				axis y line=none,
				xlabel={Data values (arb. u.)},
				tick align=outside,
				xtick={0, 10, 20, 30, 40, 50, 60, 70, 80, 90, 100, 110, 120},
				enlargelimits=0.05
			]

			\addplot[
				only marks,
				mark=*,
				mark size=2pt,
				color=gray!60,
				y filter/.expression={y + (rand)*0.1 - 0.4} 
			] coordinates {
					(12, 0.5) (18, 0.5) (22, 0.5) (25, 0.5) (28, 0.5) (31, 0.5) (35, 0.5) (38, 0.5)
					(42, 0.5) (45, 0.5) (48, 0.5) (52, 0.5) (55, 0.5) (58, 0.5) (61, 0.5) (64, 0.5)
					(68, 0.5) (72, 0.5) (75, 0.5) (82, 0.5) (115, 0.5)
				};

			\node[anchor=east, gray] at (axis cs: 8, 0.1) {Data:};

			\draw[dotted, gray!50, thick] (axis cs: 12, 0.2) -- (axis cs: 12, 2.5); 
			\draw[dotted, gray!50, thick] (axis cs: 31, 0.2) -- (axis cs: 31, 2.7); 
			\draw[dotted, gray!50, thick] (axis cs: 48, 0.2) -- (axis cs: 48, 2.7); 
			\draw[dotted, gray!50, thick] (axis cs: 64, 0.2) -- (axis cs: 64, 2.7); 
			\draw[dotted, gray!50, thick] (axis cs: 82, 0.2) -- (axis cs: 82, 2.5); 

			\draw[thick] (axis cs: 12, 2) -- (axis cs: 31, 2);
			\draw[thick] (axis cs: 64, 2) -- (axis cs: 82, 2);
			\draw[thick] (axis cs: 12, 1.7) -- (axis cs: 12, 2.3); 
			\draw[thick] (axis cs: 82, 1.7) -- (axis cs: 82, 2.3); 

			\draw[thick, fill=blue!10] (axis cs: 31, 1.5) rectangle (axis cs: 64, 2.5);

			\draw[thick, red!80!black] (axis cs: 48, 1.5) -- (axis cs: 48, 2.5);

			\node[red!80!black] at (axis cs: 49.81, 2) {$\times$};

			\node[draw, circle, inner sep=1.5pt, fill=white, thick] at (axis cs: 115, 2) {};


			\node[anchor=south east] at (axis cs: 41, 2.7) {$Q_1$(25\%)};
			\node[anchor=south, color=red!80!black] at (axis cs: 48, 2.5) {Median};
			\node[anchor=south west] at (axis cs: 54, 2.7) {$Q_3$(75\%)};

			\draw[<->, thick, color=blue!80!black] (axis cs: 31, 3.4) -- (axis cs: 64, 3.4)
			node[midway, above] {IQR = $Q_3 - Q_1$};
			\draw[dashed, blue!80!black] (axis cs: 31, 2.7) -- (axis cs: 31, 3.5);
			\draw[dashed, blue!80!black] (axis cs: 64, 2.7) -- (axis cs: 64, 3.5);

			\node[align=center, anchor=north] at (axis cs: 12, 1.2) {Minimum\\($>\text{Q}_1-1.5\cdot\text{IQR}$)};
			\node[align=center, anchor=north] at (axis cs: 82, 1.2) {Maximum\\($<\text{Q}_3+1.5\cdot\text{IQR}$)};

			\draw[->, >=stealth] (axis cs: 110, 2.7) -- (axis cs: 115, 2.2);
			\node[anchor=south, align=center] at (axis cs: 110, 2.7) {Outlier\\($>\text{Q}_3$\\$+1.5\cdot\text{IQR}$)};

			\draw[->, >=stealth, red!80!black] (axis cs: 51, 1.3) -- (axis cs: 49.81, 1.9);
			\node[anchor=north, align=center, color=red!80!black] at (axis cs: 51, 1.4) {Mean value ($\bar{x}$)};

			\node[anchor=center, color=blue!50!black] at (axis cs: 40, 1.7) {50\%};

		\end{axis}
	\end{tikzpicture}
	\caption{
		Standardized box plot statistics for an arbitrary dataset.
	}
	\label{boxplot}
\end{figure}
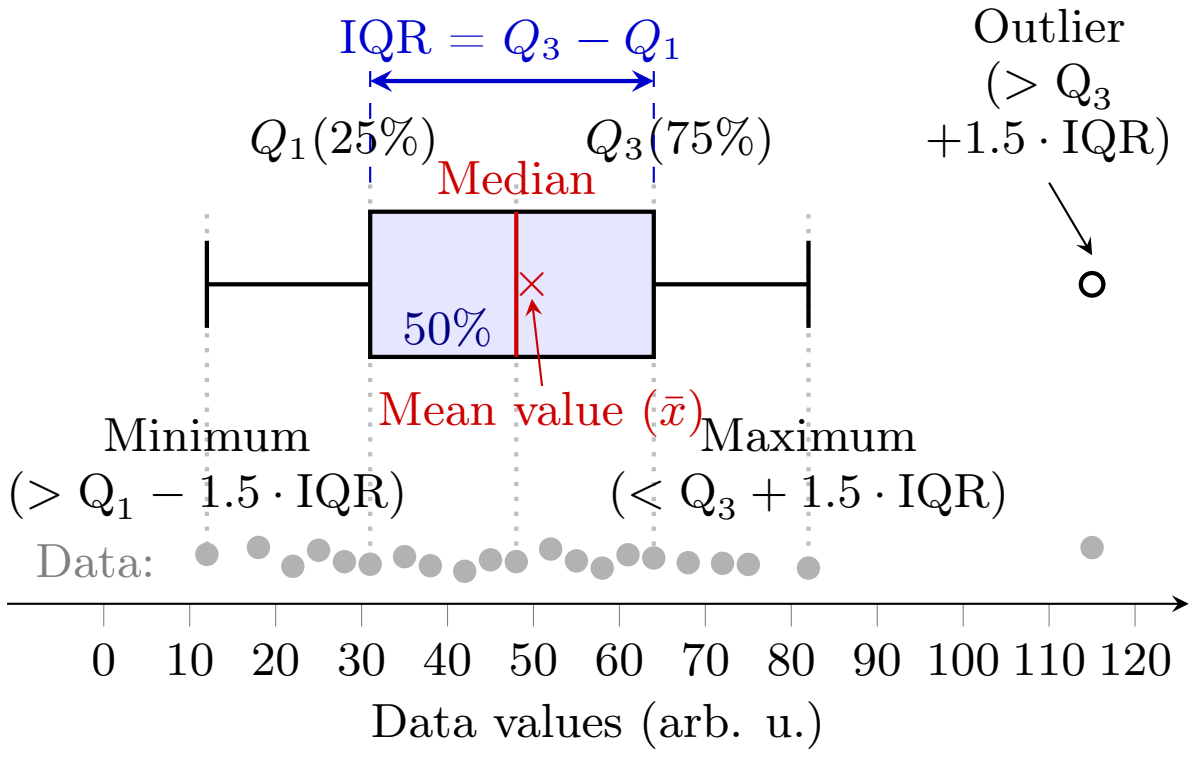

\section{References}
\bibliography{references}
